\documentclass[aps,prb,reprint,superscriptaddress,floatfix,twocolumn]{revtex4-2}

\usepackage{amsmath,amssymb}
\DeclareMathOperator{\sech}{sech}
\allowdisplaybreaks[2]
\usepackage{bm}
\usepackage{booktabs}
\usepackage{graphicx}
\graphicspath{{./}{figures/}}
\usepackage{array}
\usepackage{xcolor}
\usepackage{ulem}

\IfFileExists{silence.sty}{\usepackage{silence}\WarningFilter{nameref}{The definition of}}{}
\usepackage[colorlinks=true,linkcolor=blue,citecolor=blue,urlcolor=blue]{hyperref}

\newcommand{\rev}{}
\newcommand{\gmrev}{}

\begin{document}

\title{Temperature-gradient-driven domain walls: statistical fluctuations near the Curie temperature}

\author{Yunxi Jiang} 
\email{yunxi.jiang2@ipcms.unistra.fr}
\author{Giovanni Manfredi}
\email{giovanni.manfredi@ipcms.unistra.fr}
\affiliation{Université de Strasbourg, CNRS, Institut de Physique et Chimie des Matériaux de Strasbourg, UMR 7504, F-67000 Strasbourg, France}
\date{\today}

\begin{abstract}
We simulate thermally-driven domain wall \rev{(DW)} motion in a cobalt nanowire using a stochastic Landau--Lifshitz--Gilbert equation in which the bath temperature is rescaled to correct for the finite cell size. We show that this model allows us to explore the DW dynamical properties near the Curie temperature $T_c$, within a single theoretical framework and \rev{with fixed} material parameters. 
The observed DW displacement varies approximately linearly with the temperature gradient \rev{at fixed mean temperature} and \rev{depends on the Gilbert damping}.
Thanks to the temperature-rescaled model, we further explore the statistical distribution of the DW displacements. Its spread \rev{depends weakly on} the temperature gradient and \rev{increases} with the damping. Interestingly, it presents a nonmonotonic behavior with the nanowire width \rev{$w$}, with a minimum near \(w \approx 20\,\mathrm{nm}\).
Finally, \rev{in wider wires, the DW first moves toward the cold end and then drifts toward the hot end. This transient coldward motion results from the torque exerted by the demagnetizing field.}
\end{abstract}

\maketitle

\section{Introduction}\label{sec:introduction}
Thermal gradients provide an effective route for driving magnetic domain walls (DWs).
In a nanowire, a temperature gradient can move a DW through an entropic force associated with the temperature dependence of the wall free energy and through a thermal magnon current that transfers angular momentum to the wall~\cite{Hinzke2011,Yan2011,Schlickeiser2014}.
The direction of the motion depends on the material, geometry, and temperature range~\cite{Jiang2013,Chico2014,Hinzke2011,Yan2011,Schlickeiser2014}.
Long-range dipolar fields can also affect the motion~\cite{Moretti2017}.

\rev{Previous studies have investigated thermally driven DW motion, DW stability, and thermally activated stochastic magnetic dynamics under different conditions~\cite{Tejo2026,Gavriloaea2025,Moretti2017,Akanda2023}. 
However, near the Curie temperature, strong thermal fluctuations can reduce the magnetic order of the domains or fragment an initially single-wall configuration. Under these conditions, the DW displacement itself becomes a fluctuating quantity.
In the present work, we investigate how the loss of a well-defined single-wall structure affects the motion of the DW near the Curie temperature. In particular, it is important to determine when the DW position remains a meaningful collective coordinate and how the mean displacement and its thermal fluctuations depend on temperature, wire geometry, and damping.
}

\gmrev{To address these questions, one needs a suitable model that reproduces the loss of magnetic order when the Curie temperature $T_c$ of the material is approached.
This can be achieved through atomistic simulations, which treat the spin dynamics and the thermal fluctuations at the microscopic scale \cite{Evans2014}. However, atomistic calculations have a high computational cost.

In contrast, micromagnetic models operate at a mesoscopic scale, each computational cell representing a large number of atomic magnetic moments. Finite-temperature effects can be introduced in micromagnetics through the stochastic Landau--Lifshitz--Gilbert (sLLG) equation, where a fluctuating magnetic field with appropriate statistical properties mimics the effect of the temperature~\cite{Brown1963,GarciaPalacios1998}. However, micromagnetic models with fixed parameters underestimate thermal fluctuations close to the Curie temperature. Hence,  without further corrections, the apparent ordering temperature becomes cell-size dependent, and significantly larger (about one order of magnitude) than the correct $T_c$ \cite{Grinstein2003,Hahn2019,Courtes2024}.
The underlying physical reason for this inconsistency is that actual thermal fluctuations operate at the atomic scale, which is not resolved in micromagnetic simulations.
Earlier numerical studies on the thermal effects on DW motion using sLLG simulations \cite{Martinez2007} have encountered these limitations.}
 
\gmrev{Alternatively, the Landau--Lifshitz--Bloch (LLB) description incorporates longitudinal magnetization relaxation and can describe magnetic dynamics near and above $T_c$~\cite{Garanin1997,Chubykalo2006,
Kazantseva2008,Evans2014,Atxitia2017}, usually by adopting temperature-dependent material parameters. 
These parameters (e.g., the longitudinal and transverse susceptibility or the equilibrium magnetization magnitude) are deduced either from mean field models \cite{Gavriloaea2025,Moretti2017} or from first-principles atomistic simulations \cite{Chen2019}. In addition, near $T_c$, they generally exhibit singular behavior, which requires careful numerical treatment.
}
 
\gmrev{
In the present work, we adopt a different strategy, based on a temperature-rescaled sLLG equation with fixed micromagnetic parameters \cite{Hahn2019}. This approach relies on a rescaling of the temperature that compensates for the volume-averaging that is intrinsic to micromagnetic models. The resulting temperature-rescaled sLLG equation has been shown to correctly reproduce the Curie temperature and other steady-state properties for nickel, cobalt, and iron nanostructures \cite{Courtes2024}.
Here, we extend this approach to time-dependent and spatially inhomogeneous situations, focusing on thermal-gradient-driven DW motion in cobalt nanowires.

We show that this method can not only describe the average motion of the DW, but also its stochastic fluctuations --- and the related dispersion --- due to thermal effects.
This allows us to study DW fragmentation and thermally-driven motion close to $T_c$, with: (i) fixed micromagnetic parameters, (ii) significantly lower computational cost compared to atomistic simulations, and (iii) little or no dependence on the cell size, unlike non-rescaled sLLG simulations.
Nevertheless, it should be kept in mind that the temperature-rescaled sLLG corrects the thermal fluctuation strength and the temperature scale, but does not by itself represent a microscopic model of critical magnetic dynamics near $T_c$. 
}

\rev{As the system approaches $T_c$, thermal fluctuations become stronger, reducing the magnetic order of the domains and possibly fragmenting the DW.
Hence, the simulations must identify when the magnetic texture remains sufficiently ordered and single-walled for a collective domain-wall coordinate to be meaningful.}
In order to evaluate these effects, \gmrev{in Sec. II} we define two figures of merit that quantify the DW magnetic order, namely: (i) the amplitude of the magnetization on either side of the DW and (ii) the number of times the average magnetization profile crosses zero. 
\gmrev{In Sec. III, we use these qualitative indicators to study the structural stability of the DW under thermal fluctuations, and to delimit the regime in which the DW  position can be characterized by a single collective coordinate.}

\gmrev{Within this stable regime, in Sec. IV, we investigate} the statistical properties of the DW displacement in three one-parameter scans, varying:
(i) the cross-section of the wire, (ii) the imposed temperature gradient, and (iii) the Gilbert damping, while moving the thermal window toward \(T_c\).
\rev{Finally, we examine the role of the demagnetizing field on the direction of motion.}
\gmrev{A striking result, \gmrev{analyzed in Sec. V\rev{,}} is the transient coldward motion of the DW at short times, induced by the demagnetizing field, which contrasts with the long-time hotward motion usually observed in these scenarios.
Conclusions are drawn in Sec. VI.}

\section{Model and simulation parameters}\label{sec:model}
\subsection{Temperature-rescaled LLG model}
\rev{We consider cobalt nanowires with a square cross section of side $w$, which is referred to as the wire's {\it width} throughout this work.}
We simulate the unit magnetization field $\bm m(\bm r,t)$ using a finite-difference discretization of the stochastic LLG equation~\cite{Landau1935,Gilbert2004,Brown1963,Leliaert2017}
\begin{equation}
\frac{\partial \bm m}{\partial t}
=
-\gamma\,\bm m\times\left(\bm H_{\rm eff}+\bm H_{\rm th}\right)
+
\alpha\,\bm m\times\frac{\partial \bm m}{\partial t},
\label{eq:sllg}
\end{equation}
where $\gamma$ is the gyromagnetic ratio, $\alpha$ is the Gilbert damping, $\bm H_{\rm eff}$ is the deterministic effective field, and $\bm H_{\rm th}$ is a stochastic thermal field.
The deterministic field is
\begin{equation}
\bm H_{\rm eff}=\bm H_{\rm ex}+\bm H_{\rm ani}+\bm H_{\rm d},
\end{equation}
with
\begin{equation}
\bm H_{\rm ex}=\frac{2A_{\rm ex}}{\mu_0 M_s}\nabla^2\bm m,
\qquad
\bm H_{\rm ani}=\frac{2K_u}{\mu_0 M_s}(\bm m\cdot\hat{\bm e}_u)\hat{\bm e}_u .
\label{eq:hexhani}
\end{equation}
Here $A_{\rm ex}$ is the exchange stiffness, $K_u$ is the uniaxial anisotropy constant, $M_s$ is the saturation magnetization, and $\hat{\bm e}_u=\hat{\bm x}$ is the easy axis of magnetization.
The demagnetizing field is evaluated as a discrete convolution over the
finite-difference cells,
\begin{equation}
H_{{\rm d},\alpha}(\bm r_i)
=
-\sum_{j,\beta}N_{ij}^{\alpha\beta}M_\beta(\bm r_j),
\qquad
\bm M(\bm r_j)=M_s\bm m(\bm r_j),
\label{eq:demag_discrete}
\end{equation}
where \(\bm r_i\) is the center of cell \(i\), \(\alpha,\beta\in\{x,y,z\}\)
denote Cartesian components, and \(N_{ij}^{\alpha\beta}\) is the discrete
demagnetizing tensor coupling the \(\beta\) component of the magnetization
in cell \(j\) to the \(\alpha\) component of the demagnetizing field in
cell \(i\). For uniform rectangular cells of volume \(V_{\rm cell}\), this
tensor is obtained from the cell-averaged dipolar kernel,
\begin{equation}
N_{ij}^{\alpha\beta}
=
-\frac{1}{4\pi V_{\rm cell}}
\int_{V_i}d^3r\int_{V_j}d^3r'\,
\frac{\partial^2}{\partial r_\alpha\partial r_\beta}
\frac{1}{|\bm r-\bm r'|} ,
\label{eq:newell_tensor}
\end{equation}
where \(\bm r\) and \(\bm r'\) are continuous integration variables inside
the target cell \(V_i\) and the source cell \(V_j\), respectively.
The self-term and the off-diagonal components are evaluated with the closed-form expressions of \citet{Newell1993}, and the resulting convolution is accelerated by a fast Fourier transform~\cite{Vansteenkiste2014}.
This treatment is essential for the cross-section scan because, among the
micromagnetic terms retained here, the demagnetizing field is the only
long-range contribution whose form depends explicitly on the transverse
dimensions of the wire~\cite{Aharoni1998}.

The thermal field has zero mean and satisfies the white-noise correlator
\begin{equation}
\left\langle
H_{{\rm th},a}(\bm r_i,t)
H_{{\rm th},b}(\bm r_j,t')
\right\rangle
=
\frac{2\alpha k_{\rm B}T_{\rm num}(\bm r_i)}
{\mu_0M_s\gamma V_{\rm cell}}
\delta_{ab}\delta_{ij}\delta(t-t') .
\label{eq:fdt}
\end{equation}
Here \(a,b\in\{x,y,z\}\) denote Cartesian components, and \(T_{\rm num}\)
is the bath temperature entering the stochastic torque. 
In the temperature-rescaled sLLG scheme, \(T_{\rm num}\) is related to the physical
temperature by
\begin{equation}
T_{\rm num}(\bm r)=\frac{\Delta x}{a_{\rm eff}}T(\bm r),
\label{eq:temperature_rescaling}
\end{equation}
where \(\Delta x\) is the cubic finite-difference cell size and
\(a_{\rm eff}=0.25~\mathrm{nm}\) is the effective lattice spacing used for
cobalt ~\cite{Courtes2024}.
The rescaled temperature compensates for the loss of fluctuation strength at the coarse-grained level while leaving the deterministic micromagnetic parameters fixed~\cite{Hahn2019,Courtes2024}.
It has been successfully used in \cite{Courtes2024} to study the Curie temperature scaling with size in iron, cobalt, and nickel nanowires and nanolayers.

In the numerical simulations, the thermal field is generated independently for every cell, Cartesian component, and time step. 
For a time-step size \(\Delta t\), its discrete form is
\begin{equation}
H_{{\rm th},a}(\bm r_i,t_n)
=
\sqrt{
\frac{2\alpha k_{\rm B}T_{\rm num}(\bm r_i)}
{\mu_0M_s\gamma V_{\rm cell}\Delta t}
}\,
\xi_{i,a}^{\,n},
\label{eq:discrete_thermal_field}
\end{equation}
where \(\xi_{i,a}^{\,n}\) are statistically independent Gaussian random variables with zero mean and unit variance. 
Thus, for a nonuniform
temperature profile, the noise amplitude is evaluated locally using the temperature at the center of each finite-difference cell. 
A new realization of the thermal field is sampled at every step.

The simulations use $M_s=1.4\times10^6~\mathrm{A/m}$, $A_{\rm ex}=3.0\times10^{-11}~\mathrm{J/m}$, $K_u=5.2\times10^5~\mathrm{J/m^3}$, and a wire length $L_x=1200~\mathrm{nm}$.
The cell size is $\Delta x=2~\mathrm{nm}$ for studying the DW motion.
Time integration is performed using an explicit stochastic Heun predictor--corrector scheme with a time step of \(\Delta t=5~\mathrm{fs}\).

Throughout, \rev{$T_c\equiv T_c^{\rm bulk}=1388~\mathrm{K}$ denotes the bulk cobalt Curie temperature used to normalize temperatures. It is distinct from the finite-size ordering temperature $T_{\rm ord}(w)$ and from the finite-time fragmentation onset $T_{\rm frag}(w)$ defined in Sec.~\ref{sec:fragmentation}, which both depend on the wire's width.}\label{par:temperaturedefinitions}
A linear temperature profile is imposed along the wire,
\begin{equation}
T(x)=T_{\rm cold}+\frac{T_{\rm hot}-T_{\rm cold}}{L_x}x,
\qquad
\nabla T=\frac{T_{\rm hot}-T_{\rm cold}}{L_x},
\label{eq:gradient}
\end{equation}
with the hot side at larger $x$.
A positive DW displacement therefore denotes motion toward the hot end.
\rev{Unless stated otherwise, the displacement statistics are evaluated after $1\,\mathrm{ns}$ using ensembles of 150 independent thermal-noise realizations. Extended $5\,\mathrm{ns}$ simulations are also discussed in Secs.~\ref{sec:displacement} and \ref{sec:demag}.}\label{par:meshscope}

\subsection{DW indicators}
All DW observables are extracted from the transverse average of the easy-axis magnetization,
\begin{equation}
u_x(x,t)=\langle m_x(x,y,z,t)\rangle_{y,z} .
\label{eq:ux_profile}
\end{equation}
When the profile is single-walled and sufficiently ordered, the Walker-profile collective-coordinate description motivates the fit~\cite{Schryer1974}
\begin{equation}
u_x(x,t)\simeq a\tanh\left[\frac{x-q(t)}{\Delta(t)}\right]+b.
\label{eq:tanh_fit}
\end{equation}
Here \(q(t)\) is the wall position, \(\Delta(t)\) is the fitted wall width, \(a\) is the amplitude of the profile, and \(b\) is a small offset that allows for an asymmetry between the two domains.
For each trajectory, 
we define the displacement as $\Delta q=q(t_f)-q(0)$ with $t_f=1~\mathrm{ns}$ \rev{(or $t_f=5\,\mathrm{ns}$ where indicated)}.
The ensemble mean and standard deviation of $\Delta q$ are denoted by $\mu$ and $\sigma$.
Every run starts from a single wall placed at the center of the wire, $q(0)=0.5L_x=600~\mathrm{nm}$, so the two domains have equal length at $t=0$.
The two domains are sampled in fixed fractions of the wire length,
\begin{equation}
    \mathcal{W}_L=[0.10L_x,0.35L_x],\qquad
    \mathcal{W}_R=[0.65L_x,0.90L_x].
\label{eq:domain_windows}
\end{equation}
For $L_x=1200~\mathrm{nm}$, these windows correspond to $\mathcal{W}_L=[120,420]~\mathrm{nm}$ and $\mathcal{W}_R=[780,1080]~\mathrm{nm}$.
The spatially averaged domain orders are
\begin{equation}
    u_L(t)=\left\langle u_x(x,t)\right\rangle_{x\in\mathcal{W}_L},\qquad
    u_R(t)=\left\langle u_x(x,t)\right\rangle_{x\in\mathcal{W}_R}.
\label{eq:uLuR}
\end{equation}

Now, we introduce two figures of merit as qualitative indicators of the presence of a well-defined DW. 
The first is the domain order amplitude, defined as
\begin{equation}
    A_{\rm dom}(t)=\frac{|u_L(t)|+|u_R(t)|}{2}.
\label{eq:Adom}
\end{equation}
The threshold $A_{\rm dom}=0.5$ is used as an operational boundary between an ordered two-domain state and a state in which the DW can no longer be described by a single collective coordinate (i.e., its position $q(t)$).

The second indicator is the number of points where the average magnetization \(u_x(x,t)\) crosses zero, which is the zero-crossing count. For a well-defined DW, this number is obviously equal to unity.
One may define two zero-crossing counts.
The first is the raw count \(N_0^{\rm raw}\), obtained by counting all sign changes of the cross-section-averaged profile \(u_x(x,t)\).
This count is sensitive to small thermal fluctuations of the profile, but close to \(T_c\) it also counts short-scale fluctuations that do not correspond to separate magnetic domains.
We therefore define a macroscopic crossing count, \(N_0\), by retaining only those zero crossings that separate two domains extending over at least \(L_{\min}=10~\mathrm{nm}\).
This cutoff is larger than the grid scale \(\Delta x=2~\mathrm{nm}\) and is of the same order as the exchange-anisotropy length scale
\begin{equation}
    \ell_{AK}=\sqrt{A_{\rm ex}/K_u}\simeq 7.6~\mathrm{nm}
    \label{eq:ellAK}
\end{equation}
for the parameters used here.
Crossings separated by less than \(10~\mathrm{nm}\) are therefore treated as thermal fluctuations of the profile or as internal wall structure rather than separate macroscopic domains.
A profile is classified as structurally fragmented when \(N_0>1\).

The statistical studies reported in the forthcoming sections are restricted to cases where both \(A_{\rm dom}\ge 0.5\) and \(N_0=1\) hold throughout the analysis interval, for which the DWs are sufficiently well defined.

\section{Structural stability of the domain walls}
\label{sec:rescaling}

\subsection{\rev{Calibration} of the temperature scaling}\label{sec:calibration}
\begin{figure*}[tbp]
\centering
\begin{minipage}{0.85\columnwidth}
\raggedright
{\small (a)}\par\vspace{0.2em}
\includegraphics[width=\columnwidth]{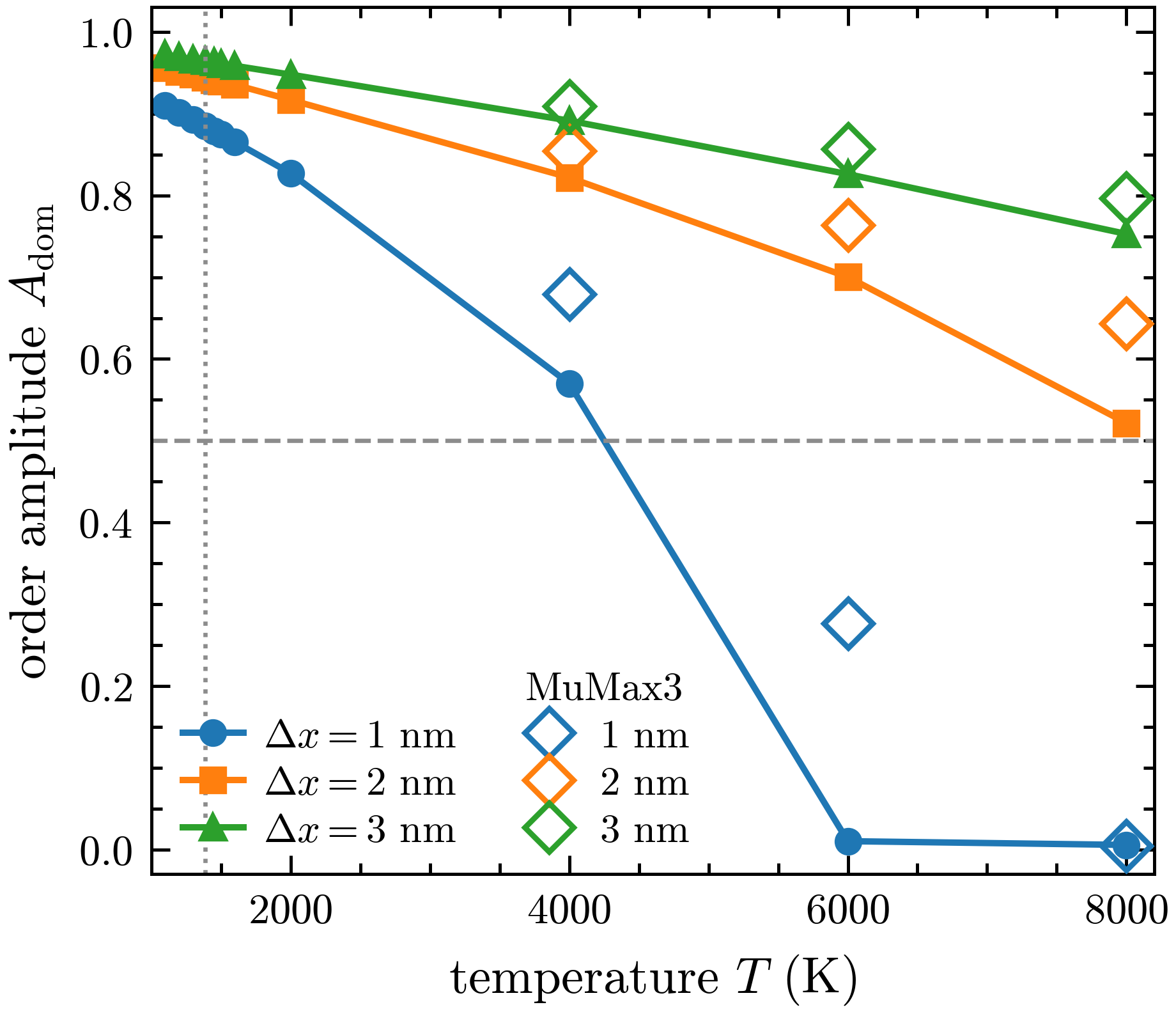}
\end{minipage}

\vspace{0.8em}

\begin{minipage}{0.85\columnwidth}
\raggedright
{\small (b)}\par\vspace{0.2em}
\includegraphics[width=\columnwidth]{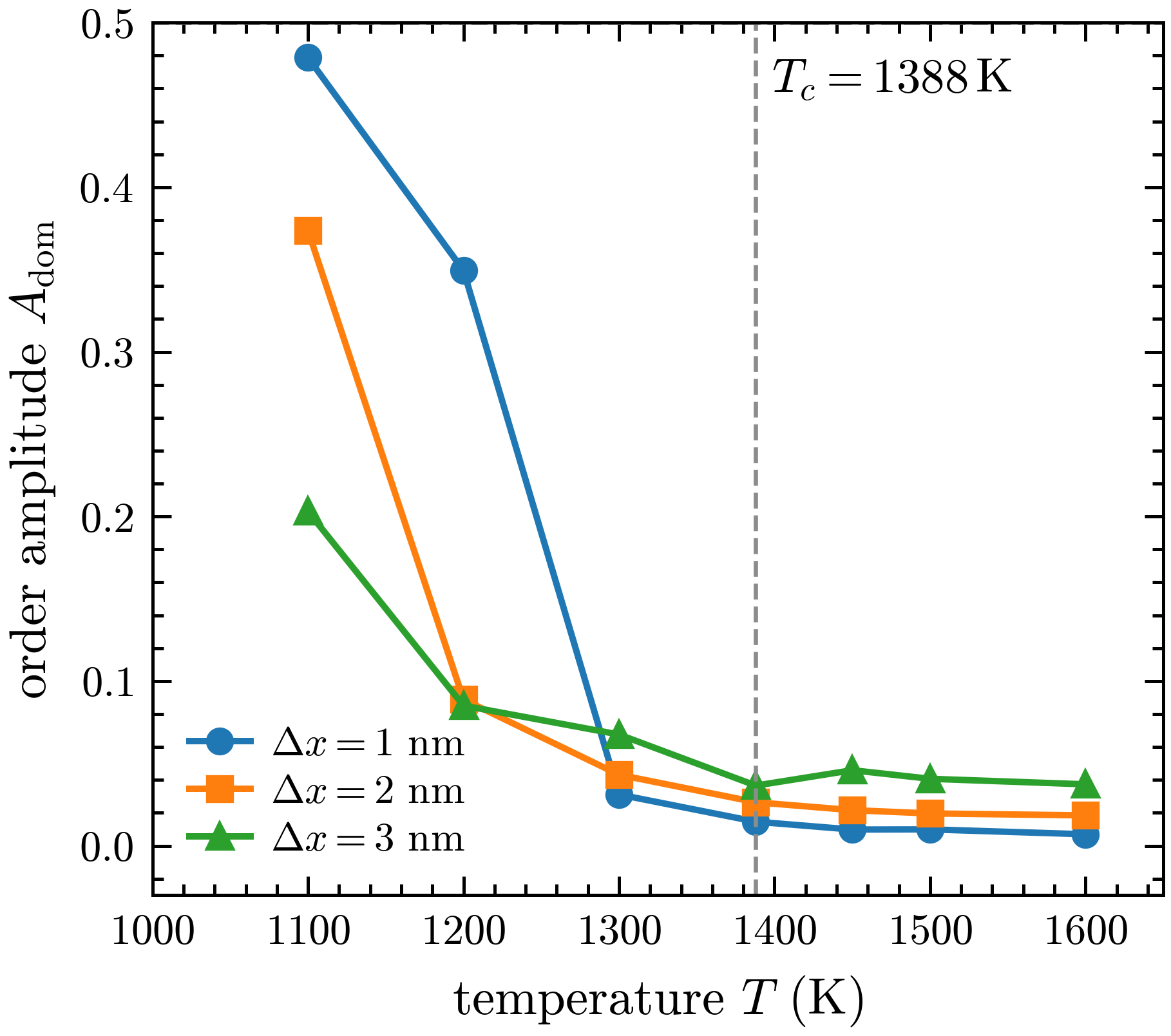}
\end{minipage}

\caption{Equilibrium domain order amplitude \(A_{\rm dom}\) as a function of physical input temperature for cell sizes \(\Delta x=1\), \(2\), and \(3~\mathrm{nm}\).
The horizontal dashed line marks \(A_{\rm dom}=0.5\), and the vertical dotted line marks \(T_c=1388~\mathrm{K}\).
(a) Without temperature rescaling, the ordered state survives to temperatures several times larger than the Curie temperature, and the apparent collapse temperature is strongly mesh dependent.
Open diamonds show MuMax3 results at 4000, 6000, and 8000 K, with colors matching the corresponding cell sizes.
(b) With the rescaling of Eq.~\eqref{eq:temperature_rescaling}, the order amplitude falls to near zero as \(T_c\) is approached, and the cell-size dependence is \rev{strongly reduced}.}
\label{fig:rescale}
\end{figure*}

\gmrev{Here, we first test the temperature rescaling of Eq.~\eqref{eq:temperature_rescaling} with a spatially uniform temperature profile, using a $1200\times12\times12~\mathrm{nm}^3$ wire.}
Figure~\ref{fig:rescale} shows the \rev{domain order amplitude} for three cell sizes.
The comparison is performed in high-damping relaxation runs with $\alpha=0.5$, which is used only to shorten the equilibration time and not in the transport calculations.
Without the rescaling of Eq.~\eqref{eq:temperature_rescaling}, Fig.~\ref{fig:rescale}(a), the ordered state persists far above the Curie temperature, and the collapse temperature depends strongly on $\Delta x$.
The $\Delta x=1~\mathrm{nm}$ curve crosses $A_{\rm dom}=0.5$ only near $4300~\mathrm{K}$, the $\Delta x=2~\mathrm{nm}$ curve only near $8000~\mathrm{K}$, and the $\Delta x=3~\mathrm{nm}$ curve remains ordered over the plotted range.
\rev{This shows that the unrescaled, fixed-parameter model has a cell-size-dependent loss-of-order temperature.}

As a benchmark study, we also ran ordinary MuMax3 simulations~\cite{Vansteenkiste2014} without temperature rescaling, using the same fixed material parameters, wire, initial wall and demagnetizing field.
Without temperature scaling, the same cell-size dependence and overestimation of the Curie temperature are also observed with the MuMax3 code [open diamonds in Fig. ~\ref{fig:rescale}(a)].

In contrast, with the temperature rescaling of Eq.~\eqref{eq:temperature_rescaling}, as shown in Fig.~\ref{fig:rescale}(b), the order is lost on the temperature scale set by \(T_c\), and \(A_{\rm dom}\) has fallen to a few percent of its low-temperature value by the time \(T_c\) is reached.
In addition, \rev{the cell-size dependence is substantially reduced, although not fully eliminated}.
These results are in accordance with those of Ref. \cite{Courtes2024}, which were obtained for spatially homogeneous magnetization profiles.

%
%

\subsection{Measures of the DW stability}\label{sec:stability}
\begin{figure*}[tbp]
\centering
\includegraphics[width=0.84\textwidth]{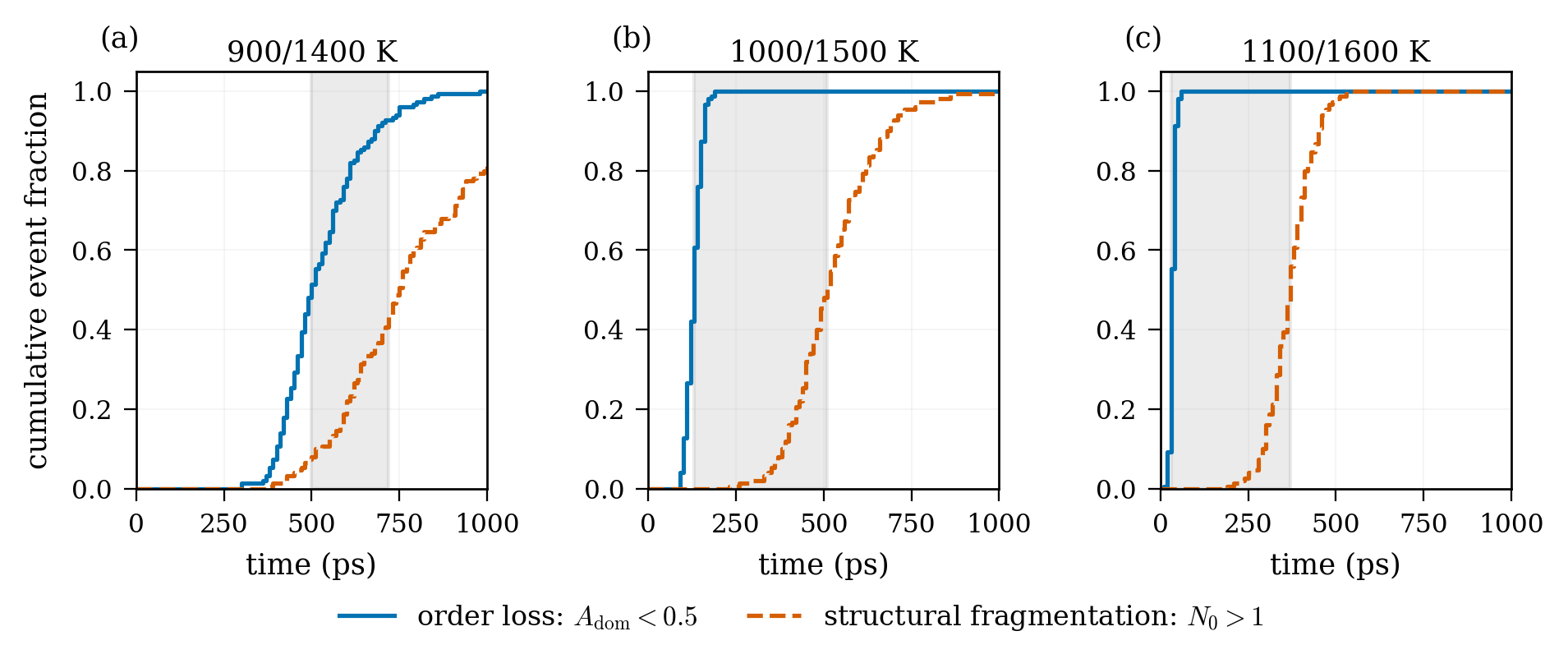}
\caption{Range of validity of the single-wall collective-coordinate description close to the Curie temperature.
Each panel corresponds to one linear-gradient temperature window, with ranges (a) \(900-1400~\mathrm{K}\), (b) \(1000-1500~\mathrm{K}\), and (c) \(1100-1600~\mathrm{K}\).
Each panel shows, over \(1~\mathrm{ns}\), the fraction of trajectories that have lost domain order, \(A_{\rm dom}<0.5\) (solid blue curve) and the fraction that have fragmented, \(N_0>1\) (dashed orange curve).
The gray band marks the time interval in which the two curves are most clearly separated.
The order-loss curve rises first in all three temperature windows, so the loss of magnetic order sets the first practical limit of the single-wall description.}
\label{fig:nearTc}
\end{figure*}

The temperature rescaling places the equilibrium order loss \rev{near the bulk cobalt temperature scale}.
However, it cannot ensure that the magnetization profile remains describable by a single DW near \(T_c\).
To determine the range in which a collective coordinate (i.e., the DW position) remains meaningful, Fig.~\ref{fig:nearTc} shows the two quantities defined in Sec. \ref{sec:model}, monitored during \(1~\mathrm{ns}\) for three runs in different temperature windows close to $T_c$.
The first is \(A_{\rm dom}\), which measures whether the two domains away from the wall remain magnetically ordered.
The second is the macroscopic zero-crossing count, \(N_0\), which measures whether the cross-section-averaged profile still contains a single wall.
In all three windows, \(A_{\rm dom}\) falls below \(0.5\) before the profile develops more than one macroscopic zero crossing, and both changes occur earlier as the temperature window is raised.
We therefore use \(A_{\rm dom}\ge0.5\) together with \(N_0=1\) to define the practical range of the collective-coordinate analysis.
Once \(A_{\rm dom}\) has fallen below this threshold, a hyperbolic tangent fit may still return a crossing position, but that position no longer represents the translation of a well-ordered single wall.

\begin{figure*}[tbp]
\centering
\includegraphics[width=0.80\textwidth]{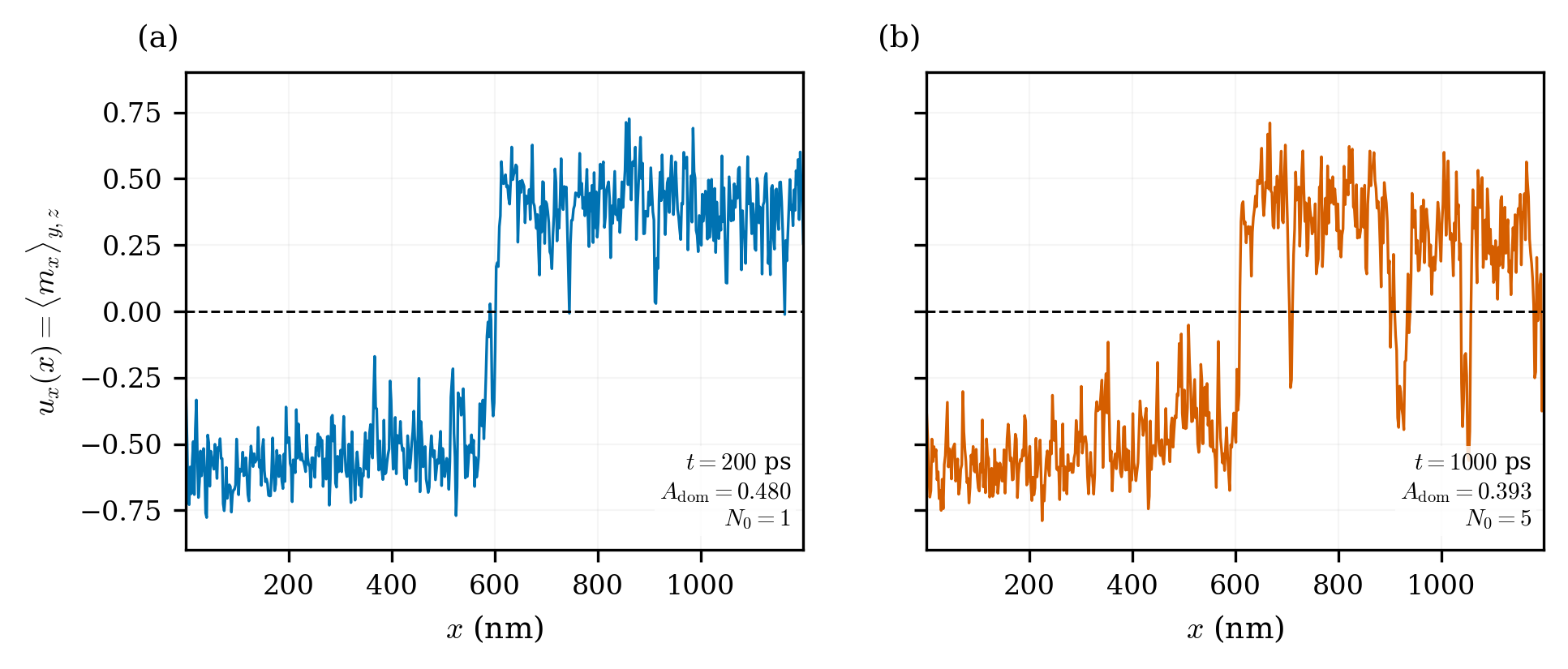}
\caption{Representative cross-section-averaged profiles $u_x(x)=\langle m_x\rangle_{y,z}$ showing two mechanisms by which the collective coordinate breaks down.
(a) Order loss with a single crossing, where $A_{\rm dom}=0.480<0.5$ while $N_0=1$.
(b) Structural fragmentation, where several macroscopic domains are present and $N_0=5$.
The horizontal dashed line marks $u_x=0$.}
\label{fig:representative_profiles}
\end{figure*}

Representative profiles show the two ways in which the single-wall description fails.
Figure~\ref{fig:representative_profiles}(a) shows a typical case that looks acceptable but is actually not.
The profile still contains a single macroscopic zero crossing, so a 
hyperbolic tangent fit can return a well-defined position of the DW. 
However, the magnetization 
away from the crossing fluctuates strongly and its domain-averaged amplitude has fallen to $A_{\rm dom}=0.48$. 
The profile therefore no longer consists of two well-ordered domains connected by a localized wall, as assumed by the collective-coordinate description. Under these conditions, changes in the 
fitted wall position can arise not only from translation of the DW, but also from the progressive deformation and loss of contrast of the magnetization profile. 
The resulting displacement can therefore no longer be interpreted unambiguously as the motion of a single DW. This demonstrates that a single 
macroscopic crossing is a necessary but insufficient condition, and motivates the use of $A_{\rm dom}$ as an independent order criterion.
Figure~\ref{fig:representative_profiles}(b) shows a case where several macroscopic domains coexist, so that a single collective coordinate \(q(t)\) cannot be defined at all.
The displacement analysis in Sec.~\ref{sec:displacement} is therefore restricted to temperature windows that avoid both situations.

\subsection{Cross-section and Gilbert damping dependence of the DW fragmentation}
\label{sec:fragmentation}

\begin{figure}[tbp]
\centering

\begin{minipage}{\columnwidth}
\raggedright
{\small (a)}\par\vspace{0.15em}
\includegraphics[width=\columnwidth]{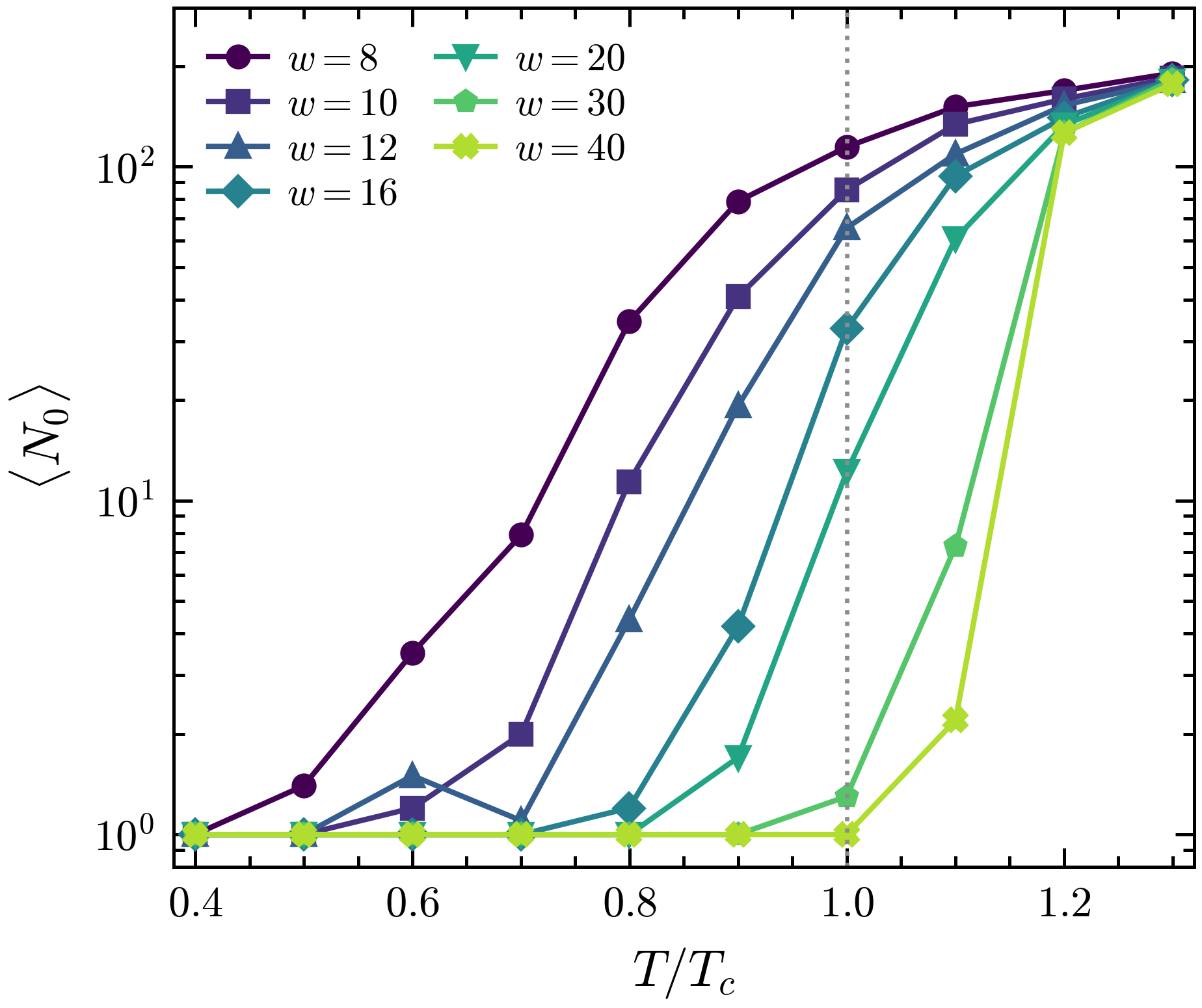}
\end{minipage}

\vspace{0.7em}

\begin{minipage}{\columnwidth}
\raggedright
{\small (b)}\par\vspace{0.15em}
\includegraphics[width=\columnwidth]{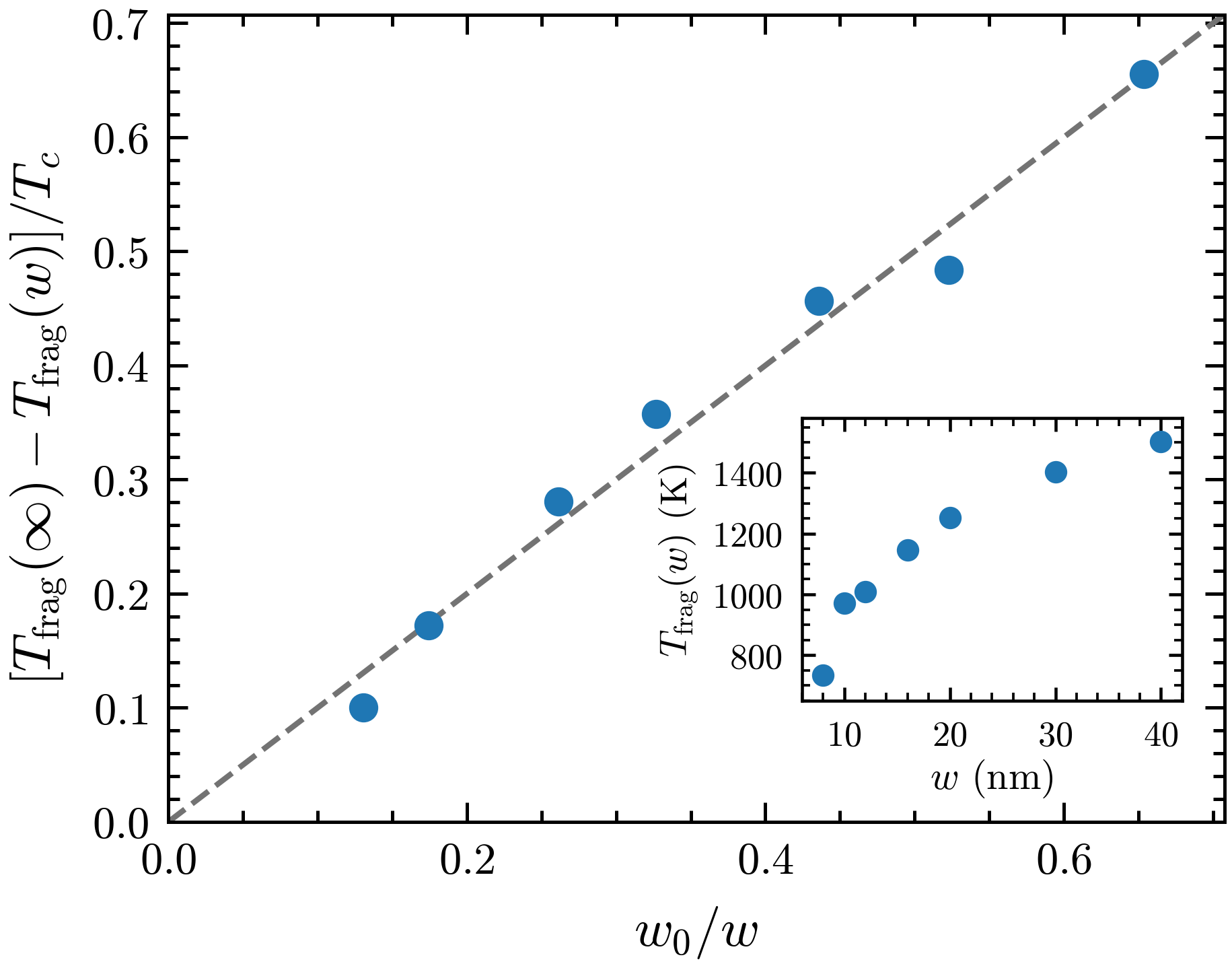}
\end{minipage}

\caption{
(a) \(\langle N_0\rangle\) versus reduced temperature \(T/T_c\) for square cross-sections with side \(w\) ranging from \(8\) to \(40~\mathrm{nm}\), at \(\alpha=0.005\).
The vertical dotted line marks \(T/T_c=1\).
The single-wall state, \(\langle N_0\rangle=1\), survives to higher temperature as the wire widens.
(b) Effect of the cross-section width on the onset temperature. The main panel shows \([\rev{T_{\rm frag}(\infty)-T_{\rm frag}(w)}]/T_c\), plotted against \(w_0/w\) with \(w_0=5.2~\mathrm{nm}\).
The onset temperature is defined by \(\langle N_0\rangle=2\).
The inset shows the original onset temperatures $\rev{T_{\rm frag}(w)}$ as a
function of width $w$. \rev{Here, $T_c=1388\,\rm K$ is the Curie temperature of bulk cobalt.}
}
\label{fig:N0width}
\end{figure}

The temperature range over which a single collective coordinate remains meaningful depends strongly on the wire cross-section.
To quantify this, we use the macroscopic crossing count \(N_0\).
Here, \(N_0=1\) corresponds to a single-wall profile, whereas \(N_0>1\) indicates that the wire has split into several macroscopic domains.
Figure~\ref{fig:N0width}(a) shows \(\langle N_0\rangle\), \rev{the ensemble average of \(N_0\) over independent realizations}, from \(2.4~\mathrm{ns}\) relaxation runs as a function of \(T/T_c\), for square cross-sections with side \(w\) ranging from \(8\) to \(40~\mathrm{nm}\) at \(\alpha=0.005\).
\gmrev{In these simulations, the temperature is uniform along the wire.}
At low temperature, all widths remain in the single-wall state with \(\langle N_0\rangle=1\).
As the temperature is raised, \(\langle N_0\rangle\) increases, indicating the appearance of multiple macroscopic domains.
This increase occurs at lower temperature in narrow wires and at higher temperature in wide wires.
Thus, narrow wires lose the single-wall profile well below \(T_c\), whereas the widest wires retain it up to approximately the Curie temperature.

The increase of \(\langle N_0\rangle\) should not be confused with the collapse of the magnetic order parameter.
The quantity \(\langle N_0\rangle\) counts macroscopic zero crossings in \(u_x(x)\), not the magnitude of the magnetization.
A value larger than one therefore means that the single-wall profile has split into several domains with alternating magnetization direction, but it does not by itself imply that the ordered magnetization has vanished.
In narrow wires, the onset temperature \(\rev{T_{\rm frag}(w)}\) for producing additional domains lies below \(T_c\).
By the time \(T_c\) is reached, these wires have already been fragmenting over a finite temperature range lower than $T_c$ and can contain many macroscopic domains.
In the widest wires, \(\rev{T_{\rm frag}(w)}\) is close to \(T_c\), so the increase of \(\langle N_0\rangle\) starts much later.
Thus, a large \(\langle N_0\rangle\) near \(T_c\) measures the loss of a single-wall structure.

We define the fragmentation onset temperature \(\rev{T_{\rm frag}(w)}\) as the temperature at which the late-time mean domain count first reaches \(\langle N_0\rangle=2\). 
This criterion marks the point where the initially single-wall profile has developed, on average, one additional macroscopic domain \rev{within the $2.4~\mathrm{ns}$ observation time}.

As shown in Fig.~\ref{fig:N0width}(b), \(\rev{T_{\rm frag}(w)}\) increases with the cross-section width.
Writing \(\rev{T_{\rm frag}(\infty)}\) for the onset temperature extrapolated to an infinitely wide wire, the data are well described over the simulated range by
\begin{equation}
\frac{\rev{T_{\rm frag}(\infty)-T_{\rm frag}(w)}}{T_c}=\frac{w_0}{w},
\label{eq:onset_fit}
\end{equation}
with \(\rev{T_{\rm frag}(\infty)}=(1.18\pm0.03)\,T_c\) and \(w_0=(5.2\pm0.3)~\mathrm{nm}\).
The quoted uncertainties are the standard errors of the two-parameter least-squares fit to the seven simulated widths.
Both are parameters of that fit rather than measured quantities, and \(\rev{T_{\rm frag}(\infty)}\) in particular is obtained by extrapolating beyond the widest wire that was simulated.
The left-hand side is the amount by which the finite cross-section lowers the onset temperature, measured in units of \(T_c\), so Eq.~\eqref{eq:onset_fit} states that this reduction is inversely proportional to the width.
The length \(w_0\) is comparable to the exchange-anisotropy length scale \(\ell_{AK}\simeq 7.6~\mathrm{nm}\), shown in Eq. \eqref{eq:ellAK}, which suggests that fragmentation is controlled by fluctuations on the scale of the wall width.
\rev{Setting $T_{\rm frag}(w)=T_c$ gives $w=29\pm4~\mathrm{nm}$, where $T_c=1388~\mathrm{K}$ is the bulk Curie temperature of cobalt. However, the ordering temperature of a finite wire may depend on its width. Therefore, this value represents the width at which the fitted fragmentation temperature equals the bulk Curie temperature, rather than the width at which fragmentation and magnetic order loss necessarily occur at the same temperature.}

\rev{To understand why $T_{\rm frag}(w)$ increases with $w$, we note that the nanowire initially has $\langle N_0\rangle=1$, and fragmentation (i.e., $\langle N_0\rangle>1$) occurs when thermal fluctuations excite additional domain walls across the cross section. Because the energy barrier required to create a new domain wall is proportional to the cross-sectional area $S=w^2$~\cite{Braun1993,Hinzke1998}, a larger width $w$ gives a higher energy barrier. Overcoming this barrier requires a higher temperature, so the fragmentation temperature $T_{\rm frag}$ increases with $w$.}\label{par:fragmentationcost} 

\begin{figure}[tbp]
\centering
\begin{minipage}{\columnwidth}
\raggedright
{\small (a)}\par\vspace{0.15em}
\includegraphics[width=\columnwidth]{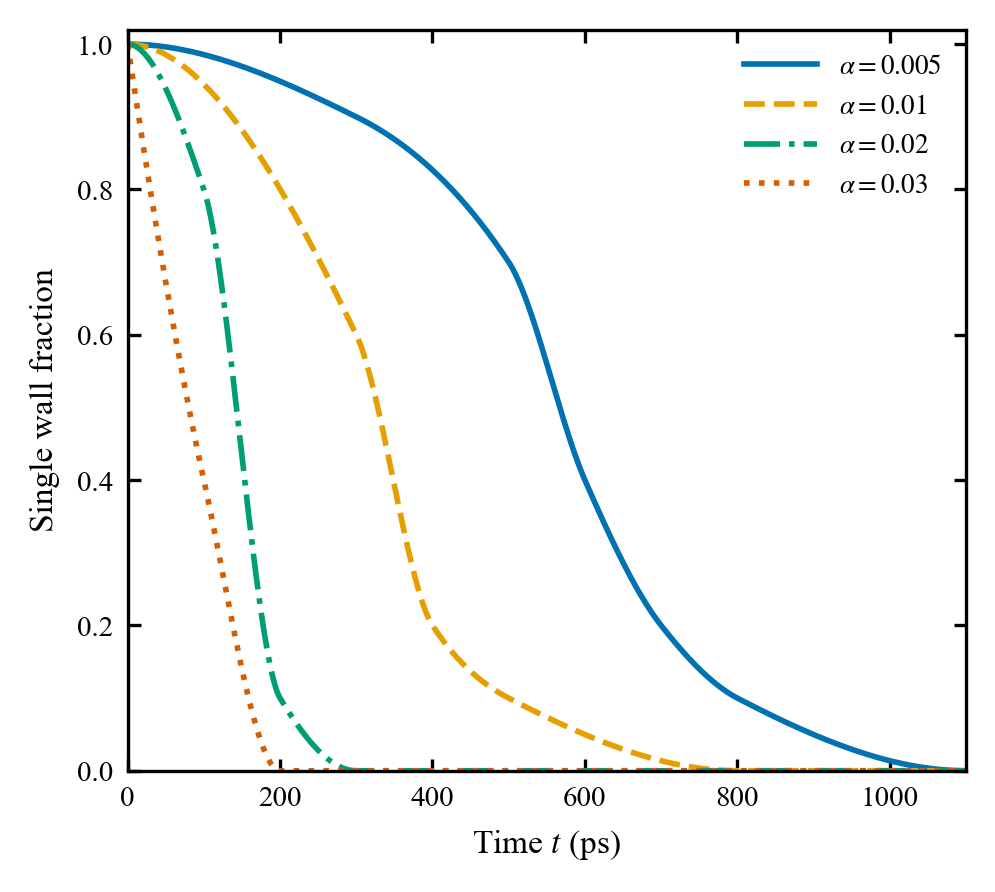}
\end{minipage}
\vspace{0.7em}
\begin{minipage}{\columnwidth}
\raggedright
{\small (b)}\par\vspace{0.15em}
\includegraphics[width=\columnwidth]{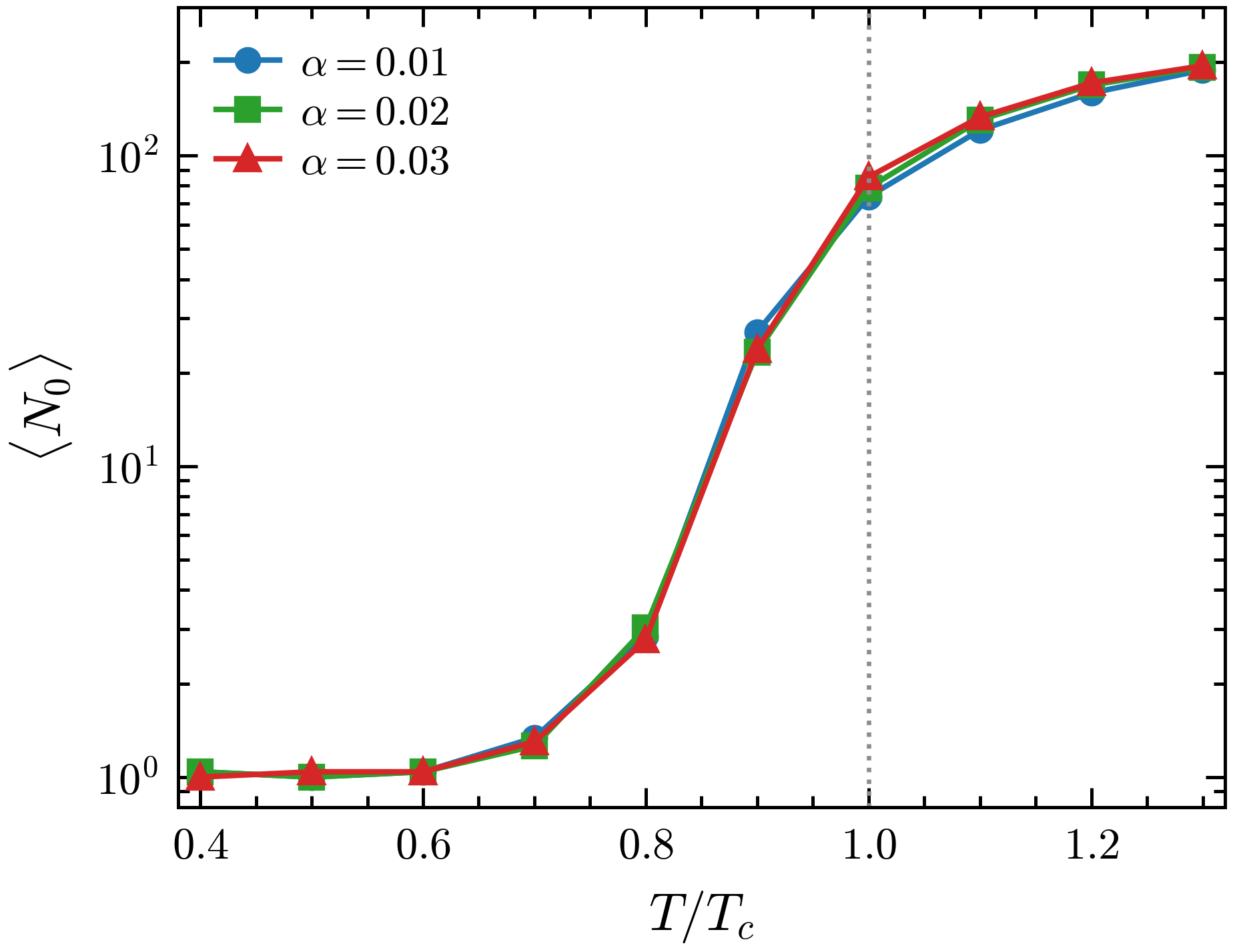}
\end{minipage}
\caption{(a) Fraction of trajectories that still contain a single macroscopic wall as a function of time, at the cross-section width \(w=12~\mathrm{nm}\) and \(T=T_c\), for 4 values of the Gilbert damping.
These are uniform-temperature relaxation runs, with the temperature fixed in space and time.
A trajectory leaves the single-wall state at its onset time \(t_{\rm frag}\), defined as the first saved time \(t_i\) at which \(N_0>1\) holds and continues to hold at \(t_i+100~\mathrm{ps}\) and \(t_i+200~\mathrm{ps}\).
The curves fall earlier as the damping increases, so a larger damping makes the wire fragment sooner.
(b) \(\langle N_0\rangle\) at the end of the \(2.4\,\mathrm{ns}\) relaxation runs, for \(\alpha=0.01\), \(0.02\), and \(0.03\), as a function of \(T/T_c\).
The vertical dotted line marks \(T/T_c=1\).}
\label{fig:collapse}
\end{figure}

We also examine how quickly the initial single-wall profile develops into multiple domains, for different values of the Gilbert damping \(\alpha\).
This analysis uses uniform-temperature relaxation runs.
The cross-section is fixed at \(w=12~\mathrm{nm}\), and each trajectory is run at a fixed value of \(T/T_c\) for \(2.4~\mathrm{ns}\).
For the onset-time distribution in Fig.~\ref{fig:collapse}, we use the runs at \(T=T_c\).
We define the fragmentation onset time \(t_{\rm frag}\) from the macroscopic crossing count \(N_0\).
A trajectory is counted as fragmented only when \(N_0>1\) persists for three consecutive saved profiles, corresponding to a \(200~\mathrm{ps}\) persistence requirement.
If this condition is not met during the run, the trajectory is discarded.
Figure~\ref{fig:collapse}(a) shows the fraction of trajectories that still contain a single wall as a function of time, for four damping values at \(T=T_c\).
Each curve starts at 1 and decreases as trajectories fragment, so a curve that falls earlier means that fragmentation sets in sooner.
The decay shifts to earlier times as the damping increases, with median onset times of about \(600\), \(400\), \(200\), and \(100~\mathrm{ps}\) for \(\alpha=0.005\), \(0.01\), \(0.02\), and \(0.03\).
Every curve reaches zero before the end of the run, so all trajectories fragment at \(T=T_c\).
The comparison therefore measures how the damping changes the time at which additional macroscopic domains first appear, while keeping the temperature and geometry fixed.

The number of domains left at the end of the relaxation is almost independent of the damping.
Figure~\ref{fig:collapse}(b) shows \(\langle N_0\rangle\) measured at the end of the \(2.4~\mathrm{ns}\) runs for \(\alpha=0.01\), \(0.02\), and \(0.03\) at \(w=12~\mathrm{nm}\).
The three curves differ by at most \(15\%\), which is small compared with the factor of nearly 200 by which \(\langle N_0\rangle\) grows over the same temperature range.
A weak increase with damping is visible above \(T_c\), but the damping clearly does not set the final number of macroscopic domains.
Instead, the final value of \(\langle N_0\rangle\) is mainly set by temperature, which controls the magnetic correlation length after relaxation.
The damping only changes how fast the system reaches that state.
Thus, increasing \(\alpha\) makes the wire fragment faster, but does not make the relaxed wire more fragmented.
This separation also explains why we could use a large damping, \(\alpha=0.5\), in the equilibrium tests of Sec.~\ref{sec:rescaling}.
The large damping speeds up the approach to equilibrium without changing the equilibrium order.
It is also consistent with the displacement statistics in the forthcoming Sec.~\ref{sec:displacement}, where the damping changes the rate of thermal spreading rather than the equilibrium magnetic state.

\section{Domain wall displacement statistics}
\label{sec:displacement}

\begin{figure}[tbp]
\centering
\includegraphics[width=\columnwidth]{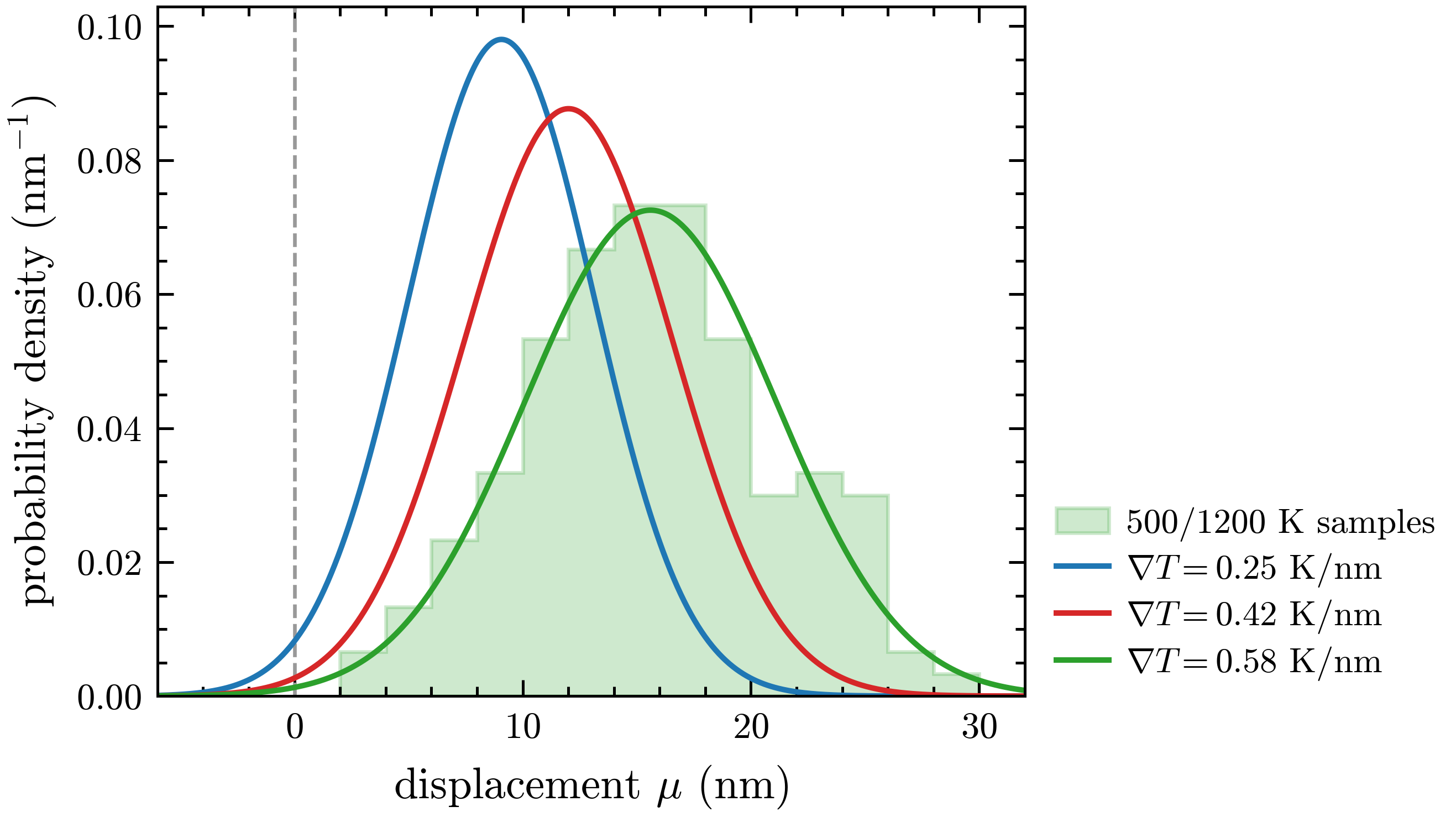}
\caption{Gaussian representation of the displacement distribution after $1~\mathrm{ns}$ at $w=12~\mathrm{nm}$ and $\alpha=0.005$.
The three curves correspond to gradients $\nabla T = 0.25$, $0.42$, and $0.58~\mathrm{K/nm}$ (windows $500-800\,\mathrm{K}$, $500-1000\,\mathrm{K}$, and $500-1200\,\mathrm{K}$), all with $T_{\rm cold}=500~\mathrm{K}$ and a linear temperature profile along the wire as given by Eq.~\eqref{eq:gradient}.
The dashed vertical line denotes zero displacement. Positive displacement is toward the hot side.
The green shaded area represents histograms for the $\nabla T = 0.58\,\mathrm{K/nm}$ case.}
\label{fig:dist}
\end{figure}

In regimes where the DW is well-defined by a collective position $q(t)$, the displacement distribution after $1\,\rm ns$ is close to Gaussian.
Figure~\ref{fig:dist} shows the fitted normal distributions for three temperature gradients at $w=12~\mathrm{nm}$ and $\alpha=0.005$.
These distributions are described by two parameters.
The mean displacement \(\mu\) measures the global drift of the wall, while the standard deviation \(\sigma\) measures the spread of the displacement distribution.

\subsection{Cross-section dependence}\label{sec:width}
\begin{figure*}[tbp]
\centering
\includegraphics[width=0.90\textwidth]{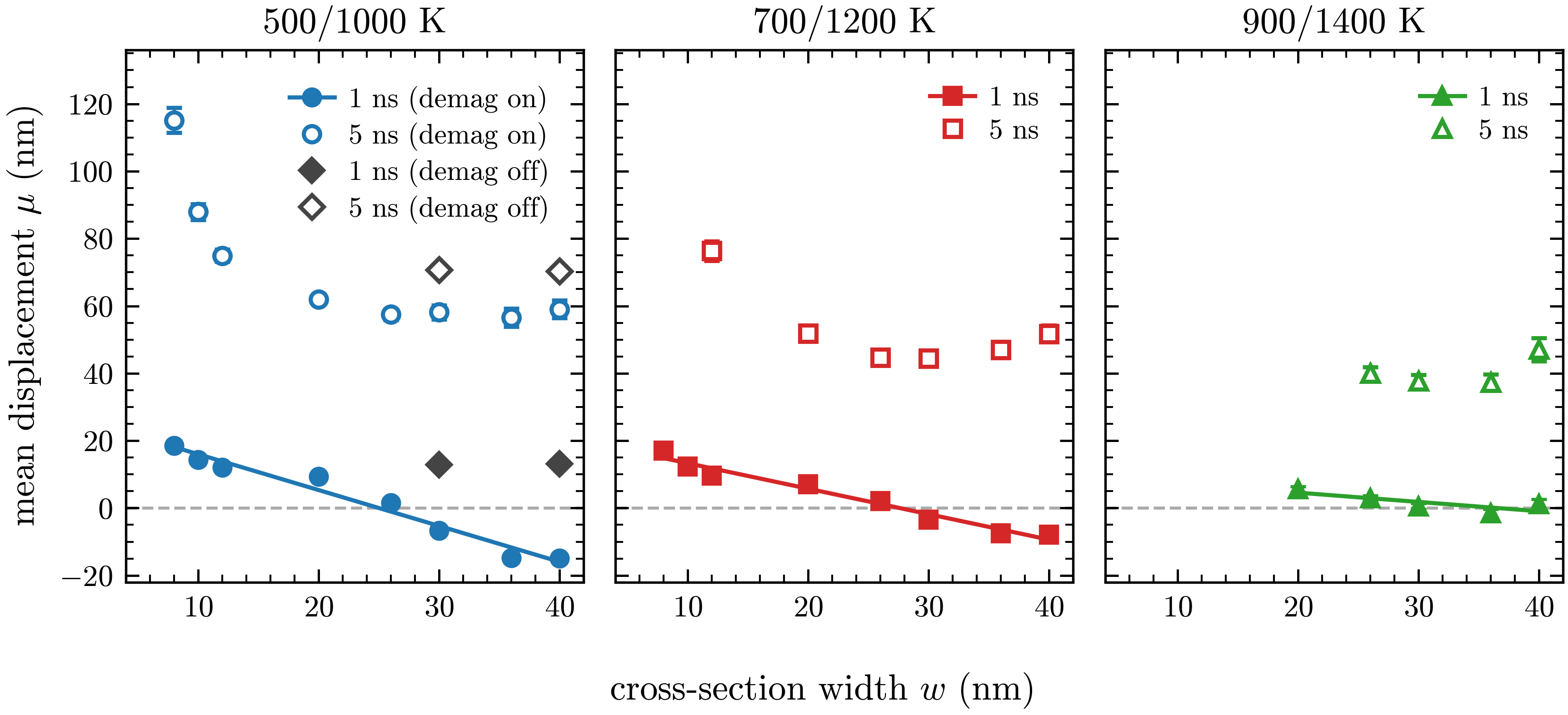}
\caption{Mean displacement $\mu$ versus square cross-section width $w$ at $\alpha=0.005$, with the demagnetizing field included, for the three thermal windows $500-1000\,\mathrm{K}$, $700-1200\,\mathrm{K}$, and $900-1400~\mathrm{K}$ in separate panels, with mean temperatures $750$, $950$, and $1150~\mathrm{K}$, \rev{evaluated at $t_f=1~\mathrm{ns}$ (filled symbols, solid curves) and $t_f=5~\mathrm{ns}$ (open symbols).}
Only widths with a well-defined wall are shown.
The narrow wires fragment at the hotter windows and are omitted.
The  \gmrev{thin horizontal} dashed line denotes zero displacement, \rev{while the solid curves are fits of Eq.~\eqref{eq:g1_mu_fit}}, applied independently to each window, with the coefficients given in the text.
\rev{The diamonds in the $500-1000~\mathrm{K}$ panel show the demagnetizing-field-off comparison at $w=30$ and $40~\mathrm{nm}$ for $1~\mathrm{ns}$ (filled) and $5~\mathrm{ns}$ (open), which remains hotward.
The net $1~\mathrm{ns}$ coldward displacement in wide wires weakens as the mean temperature approaches the Curie temperature and is close to zero at $900-1400~\mathrm{K}$, whereas at $5~\mathrm{ns}$ the net displacement is hotward across all widths.}}
\label{fig:g1}
\end{figure*}

\rev{As shown in Fig.~\ref{fig:g1}, the mean displacement over the first nanosecond is hotward in narrow wires and coldward in wide wires when the demagnetizing field is included.}
The mean displacement decreases with increasing width and changes sign between \(w=26\) and \(30~\mathrm{nm}\).
\rev{The hotward motion in narrow wires agrees in direction with earlier findings~\cite{Hinzke2011,Schlickeiser2014,Chico2014}.
The additional results here concern the width dependence of the displacement distribution and the survival of the single-wall structure as thermal disorder increases.}
\label{par:literaturecomparison}
\rev{At $t_f=1~\mathrm{ns}$,} each temperature window in Fig.~\ref{fig:g1} is fitted with the same straight line,
\begin{equation}
\mu(w)=\rev{a_1}-c_1 w,
\label{eq:g1_mu_fit}
\end{equation}
but with different coefficients.
For the \(500-1000~\mathrm{K}\) window the fit gives \(\rev{a_1}=26.6~\mathrm{nm}\) and the dimensionless slope \(c_1=1.07\).
The \(700-1200~\mathrm{K}\) window gives \(\rev{a_1}=20.9~\mathrm{nm}\) and \(c_1=0.76\).
The \(900-1400~\mathrm{K}\) window gives \(\rev{a_1}=10.1~\mathrm{nm}\) and \(c_1=0.28\).

The constant $a_1$ is an extrapolated fit coefficient, since the narrowest simulated wire is $8~\mathrm{nm}$. The zero of the fitted line,
\begin{equation}
w_{\rm c}=\frac{a_1}{c_1},
\label{eq:cancel_width}
\end{equation}
is approximately 25 and 28~nm in the two lower-temperature windows.

The full physical interpretation of the coldward motion is given in Sec.~\ref{sec:demag} and Appendix~\ref{app:torque}. In short, the demagnetizing interaction permits an angle-dependent free energy in a square wire, and the associated angular torque contributes to the coldward motion. Without the demagnetizing field, the equilibrium angular free energy is invariant under arbitrary rotations about the wire axis, and the coldward contribution vanishes.

Consider, for instance, the $500$--$1000~\mathrm{K}$ window (Fig.~\ref{fig:g1}, left panel). The domain wall starts at the center of the wire, where the initial temperature is $750~\mathrm{K}$. At this temperature, and for a narrow wire ($w = 8-12~\mathrm{nm}$), the angular torque which induces the coldward motion is weak, so that the drift is hotward. Increasing the wire width, the displacement decreases and finally becomes negative.  
As the temperature window is raised, the coldward branch becomes weaker, as seen in Fig.~\ref{fig:g1} (middle and right panels). 

\begin{figure*}[tbp]
\centering
\includegraphics[width=0.90\textwidth]{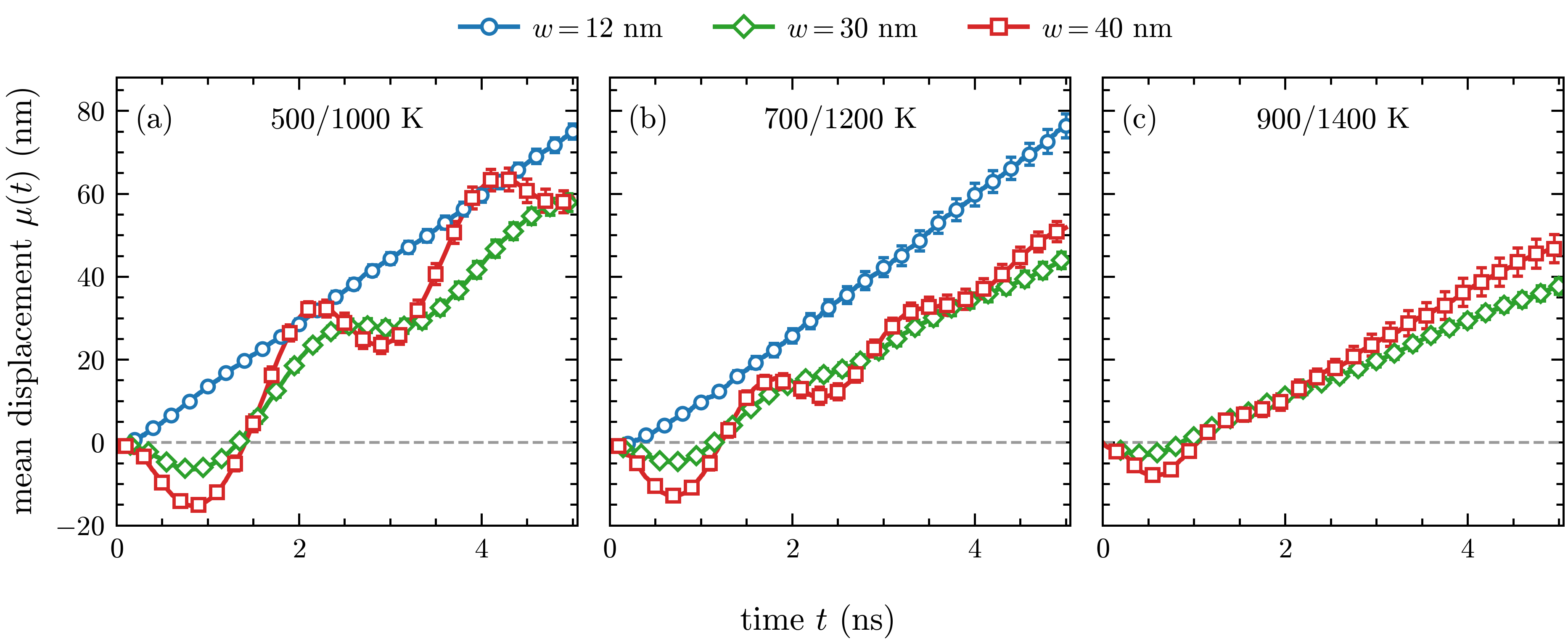}
\caption{\rev{Time-dependent mean displacement $\mu(t)$ up to $5~\mathrm{ns}$ at $\alpha=0.005$, with the demagnetizing field included, for $w=12$, $30$, and $40~\mathrm{nm}$ in the (a) $500-1000~\mathrm{K}$, (b) $700-1200~\mathrm{K}$, and (c) $900-1400~\mathrm{K}$ temperature windows ($w=12~\mathrm{nm}$ is omitted in (c) due to fragmentation).}}
\label{fig:long_mu}
\end{figure*}

To examine the motion beyond the first nanosecond, Fig.~\ref{fig:long_mu} shows the time-dependent mean displacement $\mu(t)$ up to $5~\mathrm{ns}$ for $w=12$, $30$, and $40~\mathrm{nm}$. While the narrow wire ($w=12~\mathrm{nm}$) moves monotonically hotward, the initial coldward motion in wider wires ($w=30$ and $40~\mathrm{nm}$) reverses near $t\simeq 0.8$--$0.9~\mathrm{ns}$ and turns into net hotward drift at longer times. Consequently, at $t_f=5~\mathrm{ns}$ (open symbols in Fig.~\ref{fig:g1}), the mean displacement is hotward for all widths.


\begin{figure*}[tbp]
\centering
\includegraphics[width=0.90\textwidth]{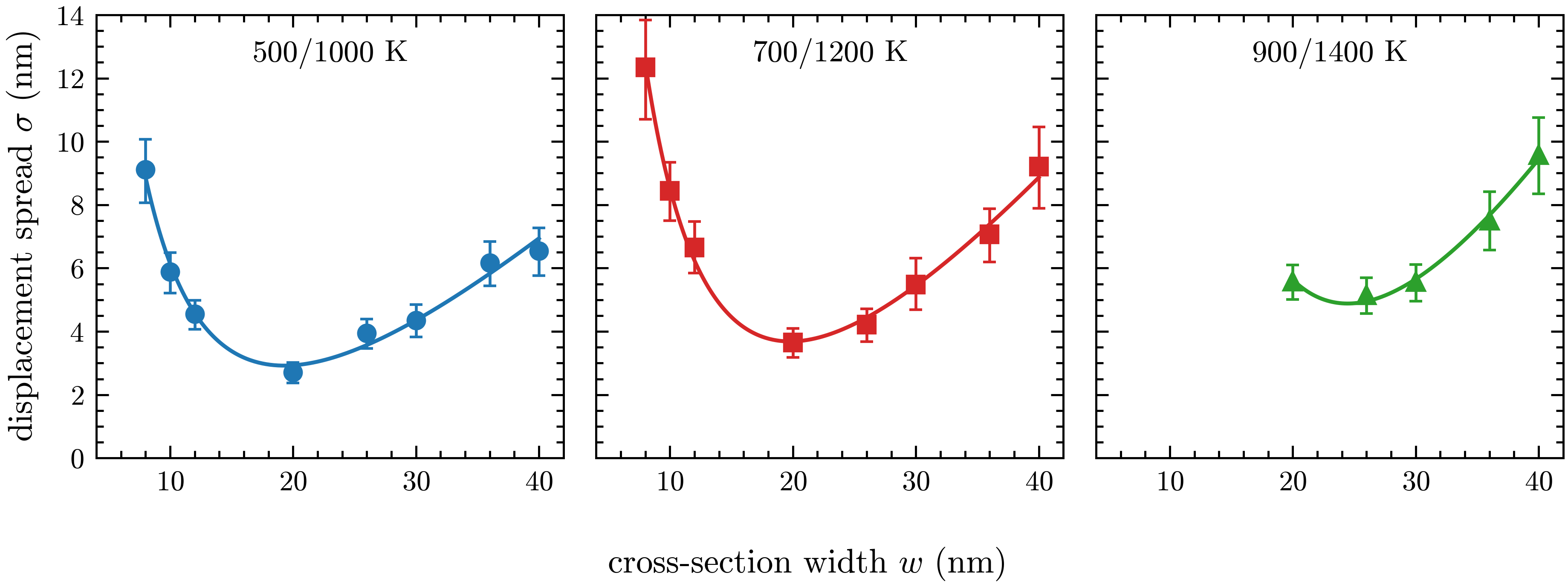}
\caption{Displacement spread $\sigma$ \rev{at $1~\mathrm{ns}$} versus square cross-section width $w$ at $\alpha=0.005$, for the same three thermal windows and the same well-defined-wall selection as Fig.~\ref{fig:g1}.
The solid curves are fits of the form of Eq.~\eqref{eq:g1_sigma_fit}, applied independently to each window, with the coefficients given in the text.
The spread is nonmonotonic in $w$, with a minimum near $w=20~\mathrm{nm}$, which grows with mean temperature.}
\label{fig:g1s}
\end{figure*}

The displacement spread \rev{at $t_f=1~\mathrm{ns}$} is shown in Fig.~\ref{fig:g1s}.
It is nonmonotonic in width and is described by
\begin{equation}
\sigma(w)=a_2+\frac{b_2}{w}+c_2 w .
\label{eq:g1_sigma_fit}
\end{equation}
The fit gives \(a_2=-11.5~\mathrm{nm}\), \(b_2=139~\mathrm{nm^2}\), and \(c_2=0.38\) for the \(500-1000~\mathrm{K}\) window, \(a_2=-16.4~\mathrm{nm}\), \(b_2=198~\mathrm{nm^2}\), and \(c_2=0.51\) for \(700-1200~\mathrm{K}\), and \(a_2=-32.1~\mathrm{nm}\), \(b_2=452~\mathrm{nm^2}\), and \(c_2=0.76\) for \(900-1400~\mathrm{K}\).

\rev{For a rigid wall, thermal diffusion produces a smaller displacement spread as the cross-sectional area increases, because the random thermal torques acting on its cells partly cancel, whereas its friction grows in proportion to the area~\cite{Miltat2018,Duine2007}. This trend is consistent with the decrease of $\sigma(w)$ on the narrow side of the minimum.
At larger widths, our analysis finds a larger spread in the displacement associated with the angular torque, as discussed in Appendix~\ref{app:torque}.
These two competing trends provide a possible physical explanation for the observed minimum in $\sigma(w)$.}\label{par:spreadinterpretation}

\begin{figure}[tbp]
    \centering
    \includegraphics[width=\columnwidth]{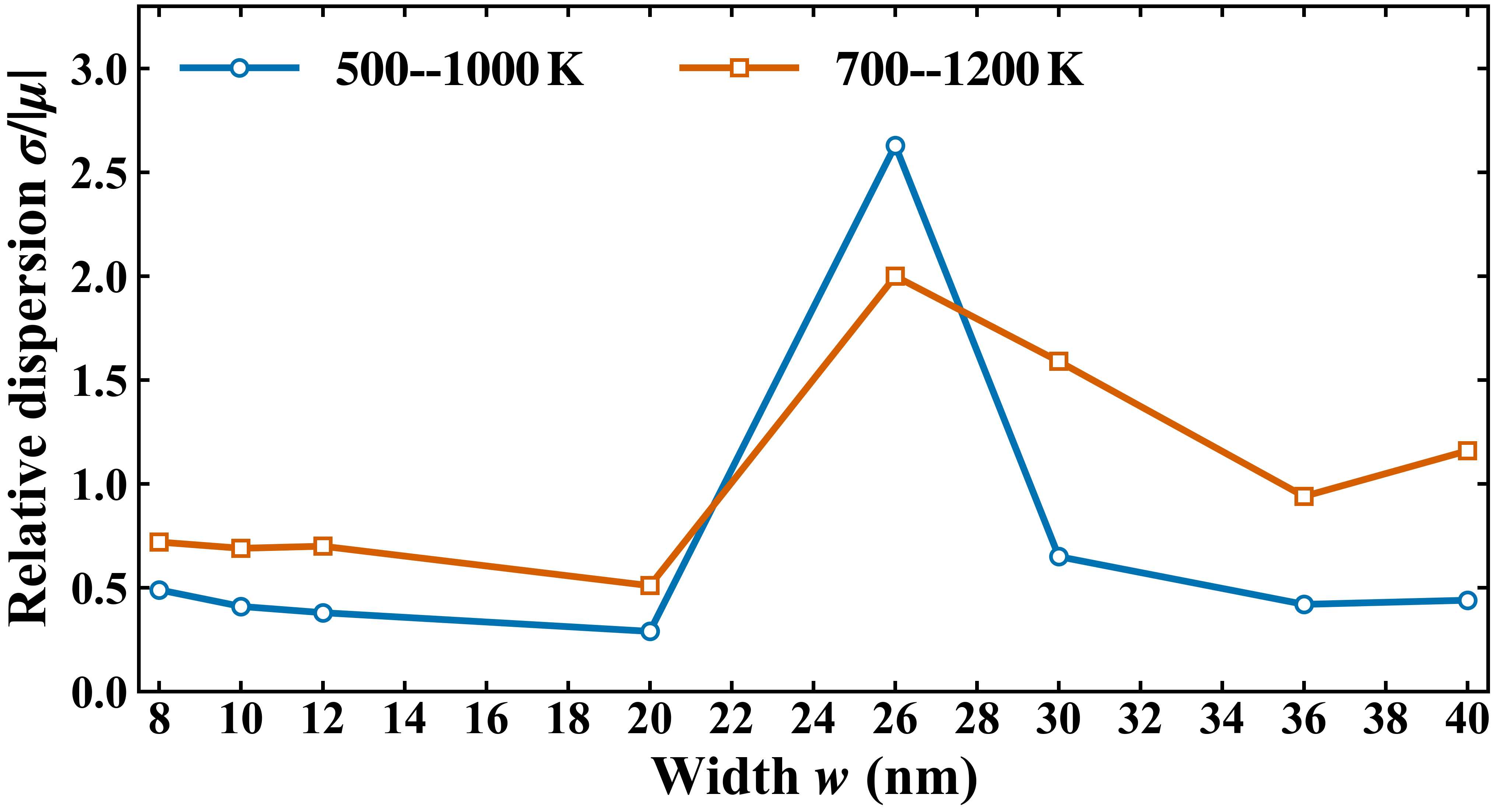}
    \caption{
    Relative displacement dispersion \(\sigma/|\mu|\) as a function
    of the square cross-section width \(w\) at \(\alpha=0.005\), for
    the \(500-1000\) and \(700-1200~\mathrm{K}\) temperature windows.
    The ratio compares the displacement spread with the magnitude of
    the mean displacement. It is smallest near \(w=20~\mathrm{nm}\),
    where the mean hotward displacement remains larger than the
    stochastic broadening, and rises sharply near \(w=26~\mathrm{nm}\),
    where the magnitude of the mean becomes small while the spread remains finite. 
    }
    \label{fig:relative_dispersion}
\end{figure}

The ratio \(\sigma/|\mu|\) compares the stochastic spread of the displacement with the magnitude of its mean drift. 
As shown in Fig.~\ref{fig:relative_dispersion}, the ratio is smallest near \(w=20~\mathrm{nm}\), where the spread is close to its minimum while the mean hotward displacement remains appreciable. In this range, the directed drift is therefore larger than the stochastic broadening.

The ratio rises sharply near \(w=26~\mathrm{nm}\), reaching \(2.63\) in the \(500-1000~\mathrm{K}\) window and \(2.00\) in the \(700-1200~\mathrm{K}\) window, where \(|\mu|\) becomes small while \(\sigma\) remains finite.
The displacement distribution can therefore extend over both positive and negative values even though its mean is close to zero. 
The peak in \(\sigma/|\mu|\) thus marks the width range in which the direction of the mean motion changes and stochastic motion becomes dominant over the net drift.
\rev{Extending the simulations to $5~\mathrm{ns}$ (not shown here) gives a qualitatively similar nonmonotonic width dependence for $\sigma(w)$, whereas the peak in $\sigma/|\mu|$ disappears because $\mu$ is positive across all widths at $5~\mathrm{ns}$. Likewise, the $5~\mathrm{ns}$ simulations for the displacement distributions and for the gradient and damping scans in Secs.~\ref{sec:gradientscan} and \ref{sec:damping} give qualitatively similar results at $5\,\mathrm{ns}$.}

\subsection{Temperature gradient dependence}\label{sec:gradientscan}
\begin{figure}[tbp]
\centering

\begin{minipage}{\columnwidth}
\raggedright
{\small (a)}\par\vspace{0.15em}
\includegraphics[width=0.94\columnwidth]{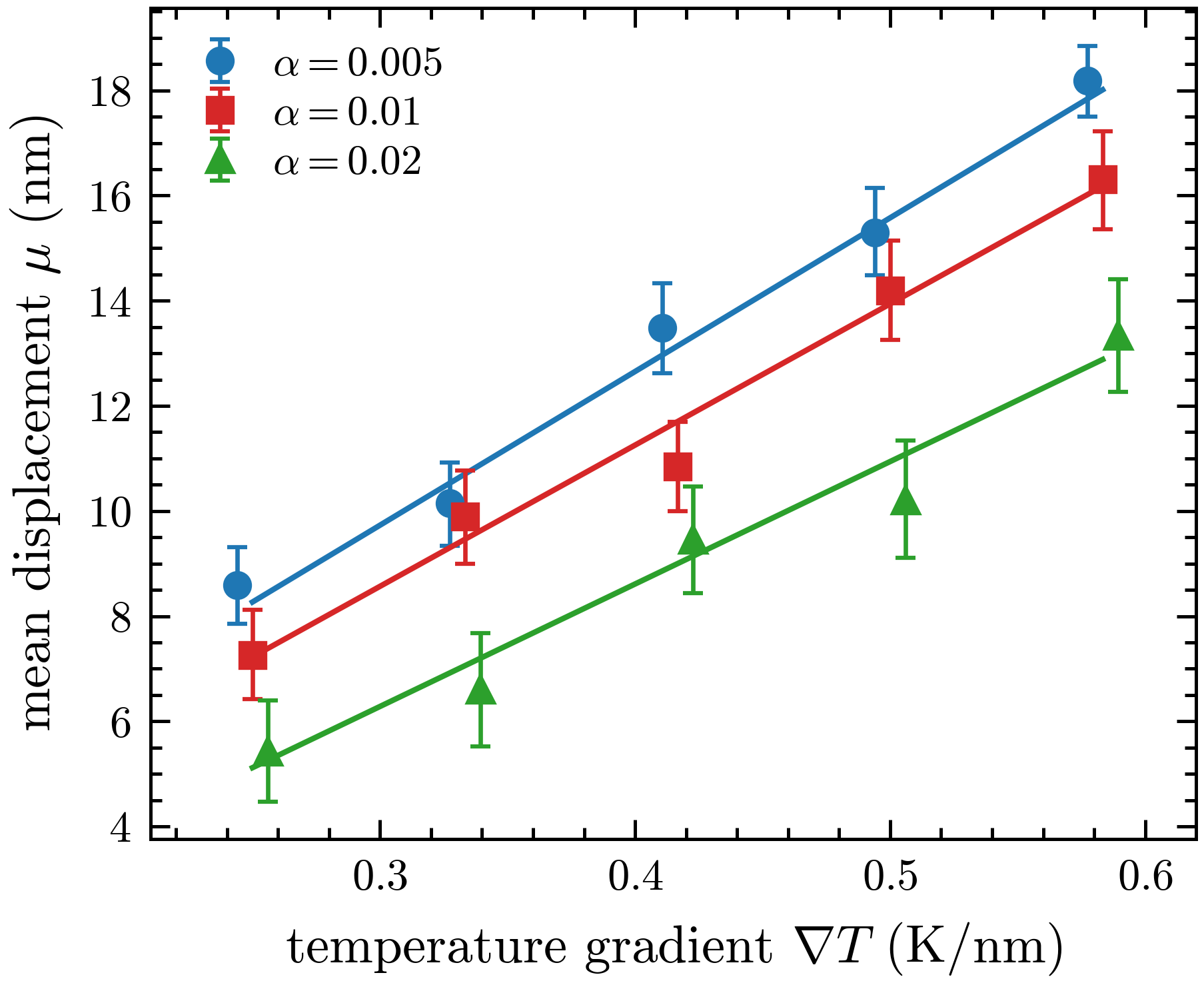}
\end{minipage}

\vspace{0.7em}

\begin{minipage}{\columnwidth}
\raggedright
{\small (b)}\par\vspace{0.15em}
\includegraphics[width=0.94\columnwidth]{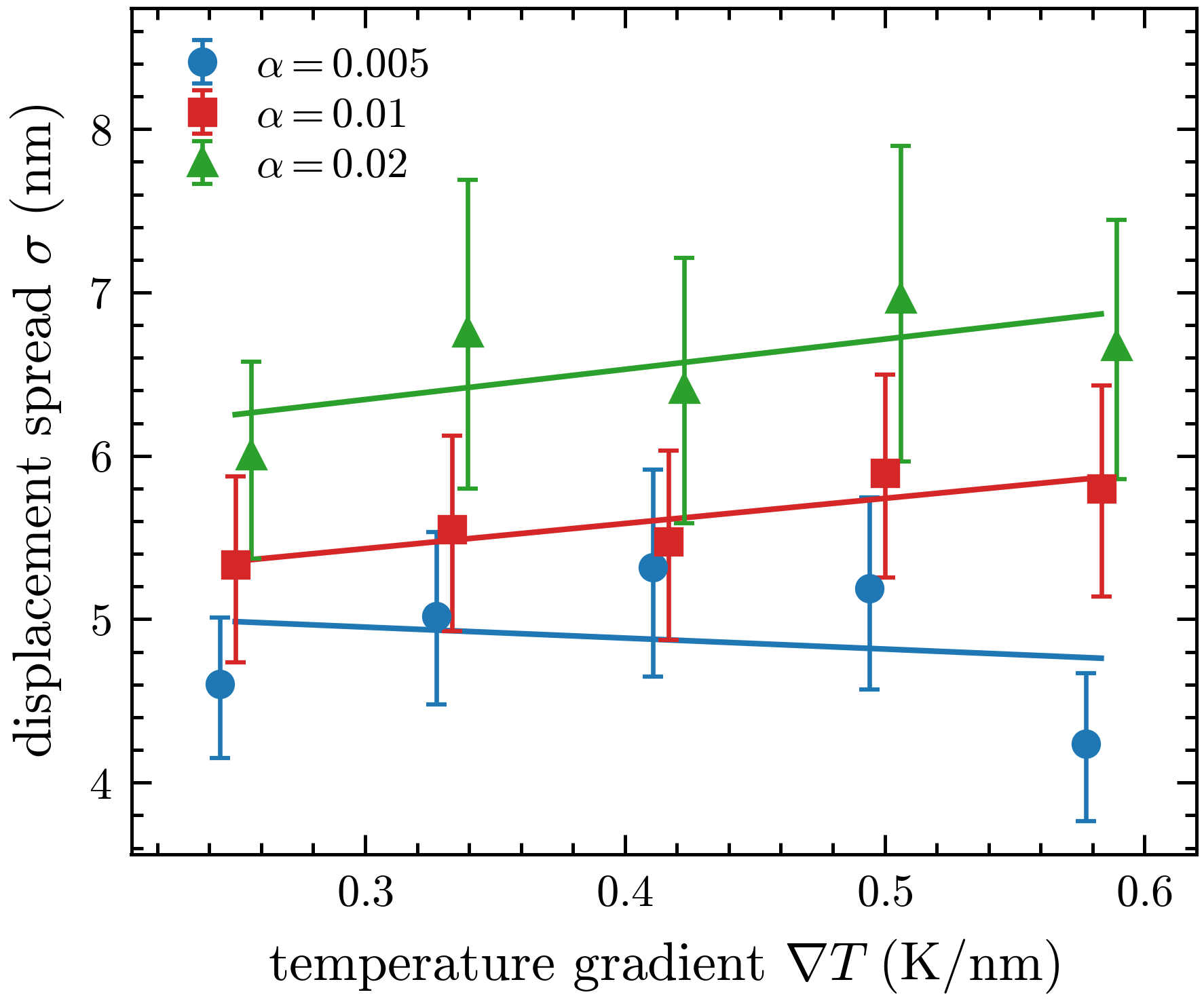}
\end{minipage}

\caption{\rev{Temperature gradient dependence at \(w=12~\mathrm{nm}\) and fixed mean temperature \(\bar T=750~\mathrm{K}\) (\(T_{\rm cold}=\bar T-\Delta T/2\) and \(T_{\rm hot}=\bar T+\Delta T/2\), with \(\Delta T\) varied from \(300\) to \(700~\mathrm{K}\)), shown for three damping values \(\alpha=0.005\), \(0.01\), and \(0.02\).
(a) Mean displacement \(\mu\) as a function of the imposed temperature gradient, with linear fits of the form of Eq.~\eqref{eq:g2_mu_fit} over the sampled range.
(b) Displacement spread \(\sigma\), with linear fits of the form of Eq.~\eqref{eq:g2_sigma_fit}.}}
\label{fig:g2}
\end{figure}

We next fix \(w=12~\mathrm{nm}\) and keep the mean temperature constant at \(\bar T=(T_{\rm cold}+T_{\rm hot})/2=750~\mathrm{K}\), setting \(T_{\rm cold}=\bar T-\Delta T/2\) and \(T_{\rm hot}=\bar T+\Delta T/2\) with \(\Delta T=T_{\rm hot}-T_{\rm cold}\) varied from \(300\) to \(700~\mathrm{K}\).
Figure~\ref{fig:g2}(a) shows that the mean displacement increases approximately linearly with $\nabla T$ at fixed $\bar T$. Within the sampled range ($0.25\le\nabla T\le0.58~\mathrm{K/nm}$), we fit the data by
\begin{equation}
\mu(\nabla T)=a_3+b_3\nabla T,
\label{eq:g2_mu_fit}
\end{equation}
where, for $\alpha=0.005$, 0.01 and 0.02, the fitted parameters are $a_3=0.96\pm0.76$, $0.51\pm0.95$ and $-0.70\pm1.06~\mathrm{nm}$, and the slopes are $b_3=29.2\pm1.8$, $26.9\pm2.2$ and $23.3\pm2.5~\mathrm{nm^2/K}$, respectively.
The constants $a_3$ in Eq.~\eqref{eq:g2_mu_fit} are empirical fit parameters describing the sampled positive-gradient interval. At fixed mean temperature, they are statistically consistent with zero, as expected by symmetry at $\nabla T=0$.
\gmrev{Additional simulations at lower temperature gradients (not shown) confirm that the mean displacement approaches zero as $\nabla T \to 0$.

Both the entropic force and the thermal magnon current can contribute to this hotward gradient-driven motion~\cite{Hinzke2011,Yan2011,Schlickeiser2014}, although the approximately linear trend alone does not separate their individual contributions.

The displacement spread at fixed $\bar T=750~\mathrm{K}$ is shown in Fig.~\ref{fig:g2}(b) and is fitted over the sampled range by
\begin{equation}
\sigma(\nabla T)=a_4+b_4\nabla T.
\label{eq:g2_sigma_fit}
\end{equation}
For $\alpha=0.005$, 0.01 and 0.02, the fitted parameters are $a_4=5.15$, $4.97$ and $5.79~\mathrm{nm}$, while $b_4=-0.67$, $1.54$ and $1.85~\mathrm{nm^2/K}$. Like Eq.~\eqref{eq:g2_mu_fit}, Eq.~\eqref{eq:g2_sigma_fit} is an empirical fit restricted to the sampled interval. With the mean temperature held fixed, $\sigma$ depends only weakly on $\nabla T$ over the sampled range, whereas it increases systematically with damping, consistent with the $\alpha$ dependence of the thermal-field variance in Eq.~\eqref{eq:fdt}.}\label{par:fixedmean}

\subsection{Damping dependence}\label{sec:damping}
\begin{figure}[tbp]
\centering
\begin{minipage}{\columnwidth}
\raggedright
{\small (a)}\par\vspace{0.15em}
\includegraphics[width=0.94\columnwidth]{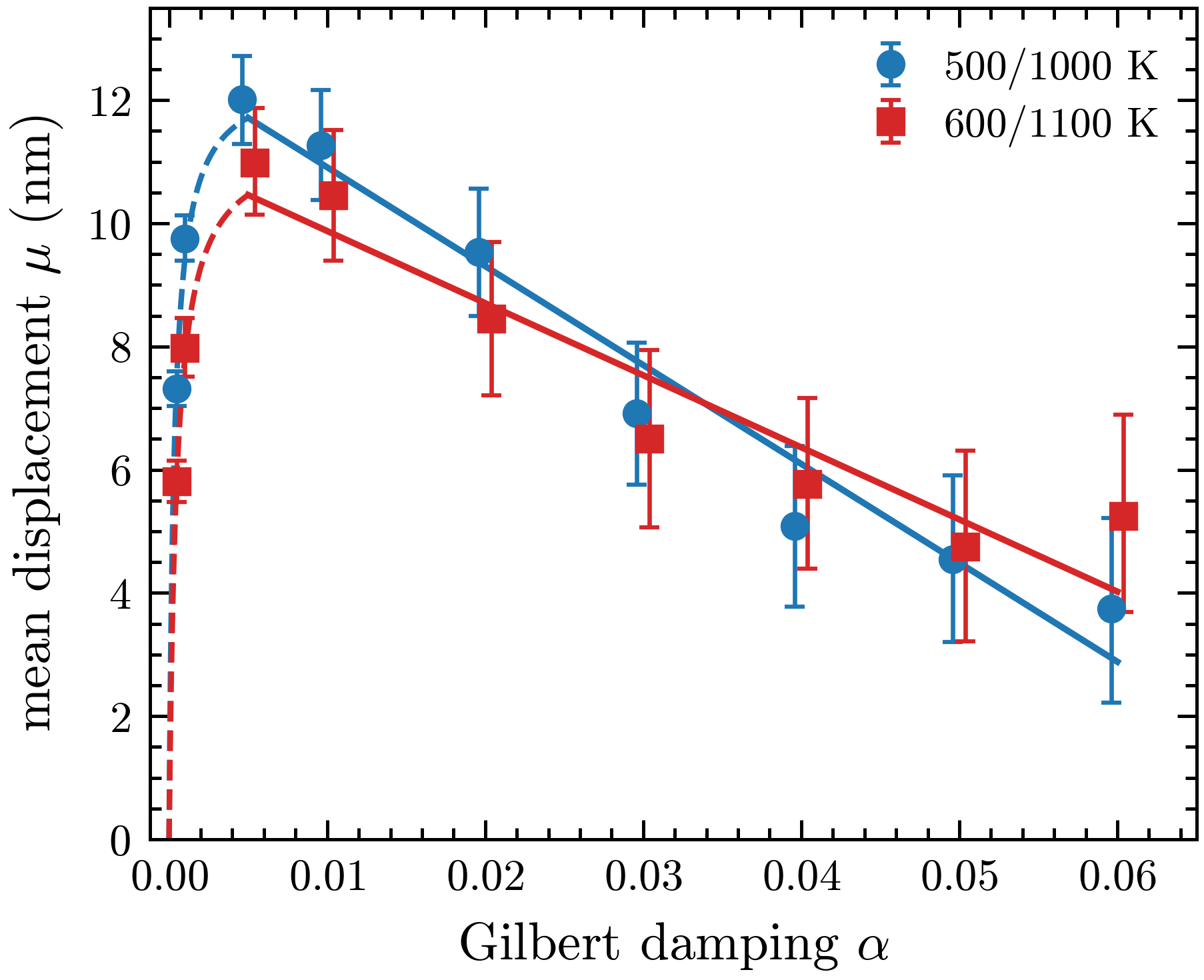}
\end{minipage}

\vspace{0.7em}

\begin{minipage}{\columnwidth}
\raggedright
{\small (b)}\par\vspace{0.15em}
\includegraphics[width=0.94\columnwidth]{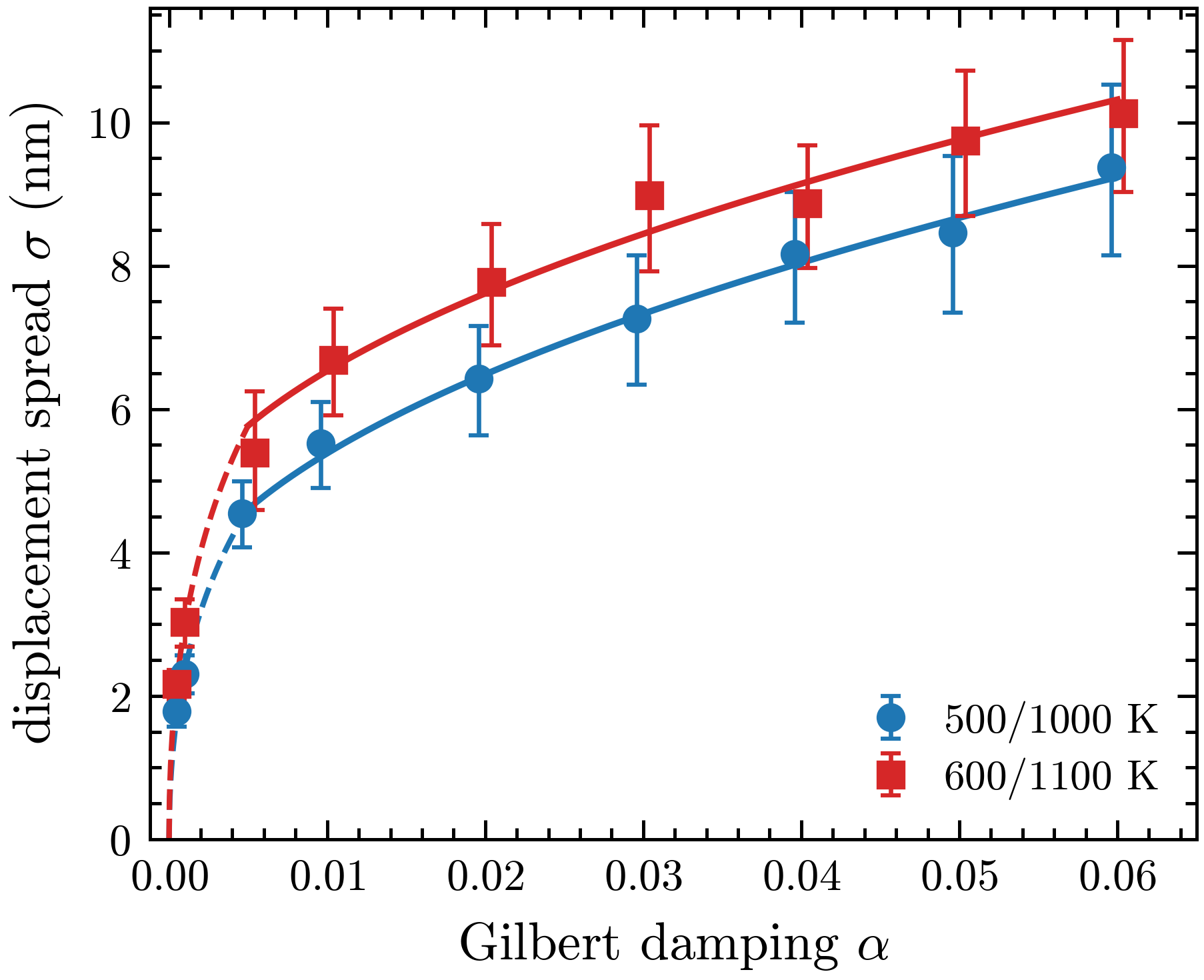}
\end{minipage}

\caption{Damping dependence at \(w=12~\mathrm{nm}\) \rev{over $0.0005\le\alpha\le0.06$} for two thermal windows, \(500-1000~\mathrm{K}\) with mean temperature \(750~\mathrm{K}\), and \(600-1100~\mathrm{K}\) with mean temperature \(850~\mathrm{K}\).
(a) Mean displacement as a function of Gilbert damping, with linear fits of the form of Eq.~\eqref{eq:g3_mu_fit} \rev{over $0.005\le\alpha\le0.06$ (solid lines)}, one per window, with the coefficients given in the text.
(b) Standard deviation as a function of damping, with square-root fits of the form of Eq.~\eqref{eq:g3_sigma_fit} \rev{over $0.005\le\alpha\le0.06$ (solid curves). Dashed curves for $\alpha<0.005$ are guides to the eye approaching zero as $\alpha\to0$.}}
\label{fig:g3}
\end{figure}

Finally, we fix the \(500-1000\,\mathrm{K}\) window and \(w=12~\mathrm{nm}\), and vary the Gilbert damping.
The mean displacement decreases approximately linearly over the explored range \rev{($0.005\le\alpha\le0.06$)}, as shown in Fig.~\ref{fig:g3}. \rev{Within this range, we fit the data by}
\begin{equation}
\mu(\alpha)=\rev{a_5}-b_5\alpha,
\label{eq:g3_mu_fit}
\end{equation}
with $\rev{a_5}=12.5~\mathrm{nm}$ and $b_5=161~\mathrm{nm}$ for the $500$--$1000~\mathrm K$ window.
This decrease is weaker than a simple \(1/\alpha\) dependence\rev{, which holds only for a steady, rigid wall driven by a damping-independent force below Walker breakdown~\cite{Schryer1974}. In the present simulations near $T_c$, the domain wall precesses and its profile fluctuates thermally, while both entropic and magnonic mechanisms contribute to the motion~\cite{Hinzke2011,Yan2011,Schlickeiser2014}, so a simple $1/\alpha$ scaling is not expected.}\label{par:dampinginterpretation}

The displacement spread follows a different trend. Figure~\ref{fig:g3}(b) is \rev{fitted over $0.005\le\alpha\le0.06$} by
\begin{equation}
\sigma(\alpha)=\rev{a_6}+b_6\sqrt{\alpha},
\label{eq:g3_sigma_fit}
\end{equation}
where $\rev{a_6}=2.73~\mathrm{nm}$ and $b_6=26.6~\mathrm{nm}$ for the same window. \rev{The constants $a_5$ and $a_6$ in Eqs.~\eqref{eq:g3_mu_fit} and \eqref{eq:g3_sigma_fit} are empirical fit parameters for the interval $0.005\le\alpha\le0.06$ and do not represent the physical values at $\alpha=0$. Additional simulations at $\alpha=0.001$ and $0.0005$ (included in Fig.~\ref{fig:g3}) confirm that for $\alpha<0.005$, both $\mu$ and $\sigma$ approach zero as $\alpha\to 0$, as expected. For the damping scan within the hotter $600-1100~\mathrm{K}$ window, the results show a similar behavior.}
\gmrev{At $5\,\rm ns$, the same trends are \rev{observed}, only with the curves $\mu(\alpha)$ and $\sigma(\alpha)$ shifted upwards.}

We next examine the time dependence of the displacement spread in the $500-1000\,\rm K$ window.
Using wall positions saved every \(10~\mathrm{ps}\), we find that \(\sigma^2(t)\) increases approximately linearly with time at all seven damping values \rev{in $0.005\le\alpha\le0.06$}. 
An unconstrained power-law fit, \(\sigma(t)\propto t^p\), gives \(p\) between \(0.46\) and \(0.57\), with a mean of \(0.51\), consistent with the diffusive value \(p=1/2\). 
A fit of \(\sigma^2(t)=\sigma_0^2+2Dt\) shows that the diffusion coefficient \(D\) increases from \(8.5\) to \(39~\mathrm{nm^2\,ns^{-1}}\) as \(\alpha\) is raised from 0.005 to 0.06.
The spread is therefore affected by the damping constant \(\alpha\), with larger damping leading to the displacement spreading faster.

\section{Demagnetizing-field contribution}
\label{sec:demag}
\gmrev{It was shown earlier [Figs.~\ref{fig:g1} and \rev{\ref{fig:long_mu}} in the $500-1000~\mathrm K$ window] that the mean displacement over the first nanosecond changes sign in the widest wires. When the demagnetizing field is turned off, this reversal does not occur anymore, as seen in \rev{Fig.}~\ref{fig:g1} (diamonds).
In this section, we provide a justification for this unexpected result. The full derivation is given in Appendix~\ref{app:torque}.
} 

\begin{figure}[tbp]
\centering
\includegraphics[width=0.94\columnwidth]{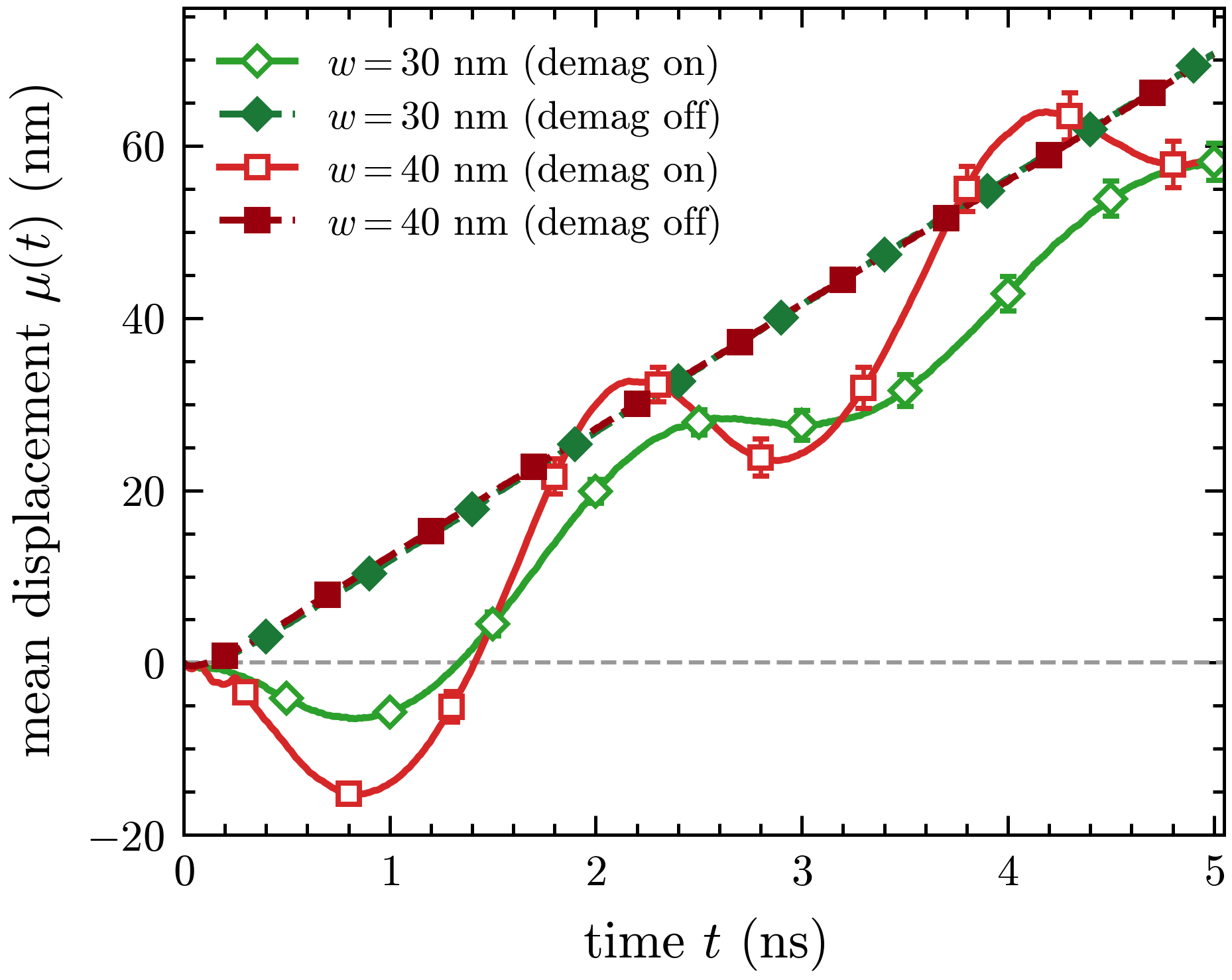}
\caption{\rev{Mean displacement $\mu(t)$ up to $5~\mathrm{ns}$ with and without the demagnetizing field at $w=30$ and $40~\mathrm{nm}$ in the $500-1000~\mathrm{K}$ window ($\alpha=0.005$).}}
\label{fig:demag_cmp}
\end{figure}

\rev{
The demagnetizing field allows the wall free energy to depend on its internal angle. For the square cross section, the angular dependence $f(\varphi)$ is
\begin{equation}
f(\varphi)=A_0+A_4\cos4\varphi
+A_8\cos8\varphi+A_{12}\cos12\varphi+\cdots,
\label{eq:angularfreeenergy_main}
\end{equation}
where $f$ is the free energy per unit cross-sectional area and $\varphi$ is the internal wall angle.
The coefficient $A_0$ is the angle-independent part, while $A_4$, $A_8$, and $A_{12}$ are the Fourier coefficients.
Without the demagnetizing field, the free energy is independent of angle and this angular torque vanishes.
Retaining the first three angular harmonics gives
\begin{equation}
\begin{aligned}
\frac{d\langle q\rangle}{dt}\simeq{}&
\bar u(t)+\frac{2\gamma A_4}{a\mu_0M_s}\langle\sin4\Phi\rangle\\
&+\frac{4\gamma A_8}{a\mu_0M_s}\langle\sin8\Phi\rangle
+\frac{6\gamma A_{12}}{a\mu_0M_s}\langle\sin12\Phi\rangle\\
&-\frac{\alpha\Delta}{a}\frac{d\langle\Phi\rangle}{dt}.
\end{aligned}
\label{eq:threeharmonicmean}
\end{equation}
The angle $\Phi$ is the azimuthal angle of the cross-section-averaged magnetization in the $(y,z)$ plane at the wall center. The quantity $\bar u(t)$ is the remaining mean velocity defined in Eq.~\eqref{eq:remainingmean} of Appendix~\ref{app:torque}. It collects the remaining effective-field, thermal, Gilbert-damping, and profile-change contributions.

For $A_4>0$, the fourfold term in Eq.~\eqref{eq:threeharmonicmean} is negative during $\pi/4<\Phi<\pi/2$ and opposes the hotward contributions as the wall rotates from $\Phi(0)=\pi/2$. Coldward motion occurs when the sum in Eq.~\eqref{eq:threeharmonicmean} is negative. Continued rotation changes the angular contribution, and the wall turns hotward when the total becomes positive.

For $w=40~\mathrm{nm}$ in the $500$--$1000~\mathrm{K}$ gradient, evaluating Eq.~\eqref{eq:threeharmonicmean} gives five direction-change times over $5~\mathrm{ns}$: $0.83$, $2.23$, $2.86$, $4.22$, and $4.79~\mathrm{ns}$, which agree closely with the turning times obtained directly from the simulation, $0.84$, $2.21$, $2.87$, $4.21$, and $4.82~\mathrm{ns}$. Over the $0$--$1~\mathrm{ns}$ interval, the mean velocity calculated from Eq.~\eqref{eq:threeharmonicmean} is $-14.23~\mathrm{nm/ns}$, in agreement with the simulated value of $-13.98~\mathrm{nm/ns}$. This close agreement confirms the validity of the derivation.

Furthermore, when the simulation is extended to $5~\mathrm{ns}$, the domain wall returns to its initial position near $1.41~\mathrm{ns}$ and reaches a net hotward displacement of $+59~\mathrm{nm}$ at $5~\mathrm{ns}$, demonstrating that the coldward motion observed during the first nanosecond is transient.
Figure~\ref{fig:demag_cmp} compares the $5~\mathrm{ns}$ mean displacement trajectories with and without the demagnetizing field at $w=30$ and $40~\mathrm{nm}$. 

The demagnetizing torque can also be evaluated directly as
\begin{equation}
\tau_{\rm demag}(t)=\mu_0M_s\int_V
\bm H_{\rm d}\cdot(\hat{\bm x}\times\bm m)\,dV.
\label{eq:directdemagtorque_main}
\end{equation}
Its contribution to the mean displacement is
\begin{equation}
\left\langle\int_0^t
\frac{\tau_{\rm demag}(s)}{2a(s)JS}\,ds\right\rangle,
\qquad J=\frac{\mu_0M_s}{\gamma},
\label{eq:directdemagdisplacement_main}
\end{equation}
which contributes $-28.9~\mathrm{nm}$ at $t\simeq0.945~\mathrm{ns}$, when the mean total displacement reaches its minimum, supporting its role in the coldward motion.}

\section{Conclusion}\label{sec:conclusion}
\gmrev{We have used the temperature-rescaled sLLG model \cite{Hahn2019,Courtes2024} to study the properties of DWs in a cobalt nanowire near the Curie temperature. We focused, in particular, on the structural stability of the DW against thermal fluctuations, and its motion driven by a temperature gradient. Our work extends the earlier results of Ref. \cite{Courtes2024}
to time-dependent and spatially inhomogeneous situations. It also addresses the temperature-gradient-driven motion of the DW as a stochastic phenomenon, and analyzes its statistical properties.}

The equilibrium tests show that the rescaled stochastic bath places the loss of magnetic order on the Curie temperature scale and \rev{substantially reduces} the cell size dependence of the order collapse. 
Such temperature rescaling lets the same micromagnetic model describe both the driven wall motion and the breakdown of the single-wall picture as $T_c$ is approached.
This approach allows us to study statistical fluctuations near $T_c$.
\gmrev{However, since the magnetization keeps a fixed length and the material parameters are temperature-independent, this remains a phenomenological --- yet accurate --- description rather than a microscopic model of critical dynamics.}

The validity of the collective coordinate (i.e., the position of the DW) was checked with two diagnostics: (i) the domain order amplitude \(A_{\rm dom}\) measures whether the two domains remain ordered, and (ii) the macroscopic crossing count \(N_0\) measures whether the averaged profile still contains a single wall. These diagnostics show that the wall coordinate fails either when the domains lose magnetic order or when the profile breaks into several macroscopic domains. 

The temperature at which the DW fragments, \(\rev{T_{\rm frag}(w)}\), increases with the cross-section width of the nanowire and reaches \rev{the bulk Curie-temperature reference} \(T_c\) near \(w\simeq 29~\mathrm{nm}\). For \rev{narrower} wires, \(\rev{T_{\rm frag}(w)} < T_c\). Time-resolved relaxation runs further showed that Gilbert damping $\alpha$ changes the time at which fragmentation appears, while the late-time structure of the fragmented state is controlled mainly by the temperature and \rev{nearly} independent of $\alpha$.

As long as the DW is well-defined, the thermal gradient drives it towards the hot region \rev{at long times}.
The mean displacement increases approximately linearly with the imposed temperature gradient and decreases with damping \rev{over $0.005\le\alpha\le0.06$, before turning over toward zero as $\alpha\to0$}. This damping dependence \rev{over $0.005\le\alpha\le0.06$} is much weaker than the \(1/\alpha\) scaling expected for a damping-independent force acting through the rigid wall mobility \rev{below Walker breakdown}. 

The statistical distribution of the DW displacements is approximately Gaussian. Its spread follows a nonmonotonic curve with the nanowire width\rev{, depends weakly on the temperature gradient at fixed mean temperature,} and increases approximately as \(\sqrt{\alpha}\) \rev{over $0.005\le\alpha\le0.06$} as a function of the damping.
Following the spread in time shows an approximately diffusive growth,
with \(\sigma(t)\propto t^{1/2}\) over the simulated time interval.

Interestingly, the displacement \rev{over the first nanosecond} changes sign when the nanowire width is increased, going from hotward to coldward for \rev{wide} wires.
This sign change is caused by the demagnetizing field, as could be shown in two simulations without the demagnetizing field, for which the displacement of the DW remains hotward. 
In contrast, when the demagnetizing field is included, the same wires move toward the cold end \rev{during the first nanosecond. Our analytical derivation and extended $5~\mathrm{ns}$ simulations show that this coldward motion is a transient driven by the fourfold magnetostatic angular torque during DW precession, which weakens near $T_c$ and reverses into net hotward drift at longer times.}

In summary, the rescaled temperature method allowed us to explore the DW dynamical properties near the Curie temperature, within a single theoretical framework and \rev{with fixed} material parameters. 
Our approach also gives access to the thermal fluctuations of the driven DW motion in the dynamical regime close to \(T_c\).
This is the regime where the fluctuations are largest, for which the mean displacement on its own is no longer a sufficient description of the motion and one needs to evaluate its statistical distribution (or at least its second moment, the spread or variance).

These results suggest direct experimental checks. Steady temperature gradients along nanowires can be generated by on-chip Joule heaters or by focused laser and plasmonic absorbers, techniques already used to drive and image domain walls in metallic wires and insulating garnets~\cite{Torrejon2012,Jiang2013,Moretti2017}. 
The thermal magnon currents invoked here are also the currents that underlie the spin Seebeck effect~\cite{Uchida2008}. 
The near-\(T_c\) regime is likely more accessible in low Curie temperature magnets than in cobalt itself. Possible platforms include the garnet films of Ref.~\cite{Jiang2013} and dilute magnetic semiconductors, where domain wall motion close to \(T_c\) has been studied~\cite{Yamanouchi2007}. 
The most direct signatures that may be assessed experimentally are the \rev{transient} reversal of the mean displacement at large nanowire cross-sections, the disappearance of this reversal as the thermal window approaches \(T_c\), \rev{and the damping dependence of the drift and of the spread}. The damping trends could be tested through controlled damping enhancement, for example, by rare-earth doping.

\section*{Acknowledgments}
We acknowledge financial support by the Interdisciplinary Thematic
Institute QMat, as part of the ITI 2021-2028 program of the University of Strasbourg, CNRS
and INSERM, IdEx Unistra (ANR 10 IDEX 0002), SFRI STRAT’US project (ANR 20 SFRI
0012), and ANR-17-EURE-0024 under the framework of the French Investments for the Future
Program. 

\appendix

\section{\rev{Angular free energy}}
\label{app:torque}

We take the wire axis to be $x$, with positive displacement pointing toward the hot end in the $500$--$1000~\mathrm{K}$ protocol. The integration region $V=S\times[x_1,x_2]$ ($S=w^2$) is fixed in the laboratory frame and contains the wall. Here $J=\mu_0M_s/\gamma$.

Projecting Eq.~\eqref{eq:sllg} onto $\hat{\bm x}$ and integrating over $V$ yields
\begin{equation}
-J\frac{d}{dt}\int_V m_x\,dV
=\tau_c+\tau_{\rm th}
-\alpha J\int_V(\hat{\bm x}\times\bm m)\cdot\dot{\bm m}\,dV,
\label{eq:balanceexact}
\end{equation}
where
\begin{equation}
\begin{aligned}
\tau_c&=\mu_0M_s\int_V\bm H_{\rm eff}\cdot(\hat{\bm x}\times\bm m)\,dV,\\
\tau_{\rm th}&=\mu_0M_s\int_V\bm H_{\rm th}\cdot(\hat{\bm x}\times\bm m)\,dV.
\end{aligned}
\label{eq:torques}
\end{equation}
Writing the cross-section-averaged profile [Eq.~\eqref{eq:ux_profile}] with its fit residual $r(x,t)$ retained,
\begin{equation}
u_x(x,t)=a(t)\tanh X+b(t)+r(x,t),\qquad
X=\frac{x-q(t)}{\Delta(t)},
\label{eq:fit}
\end{equation}
with $a(t)>0$ (so $u_x\simeq b\mp a$ on the left and right), we have $\int_V m_x\,dV=S\int_{x_1}^{x_2}u_x\,dx$. Differentiating Eq.~\eqref{eq:fit} with respect to $t$ and integrating over $[x_1,x_2]$ in the far-boundary limit $q-x_1\gg\Delta$ and $x_2-q\gg\Delta$ (where $[\tanh X]_{X_1}^{X_2}\simeq 2$, $[X\tanh X-\ln\cosh X]_{X_1}^{X_2}\simeq 0$, and $\Delta[\ln\cosh X]_{X_1}^{X_2}\simeq x_1+x_2-2q$) gives
\begin{align}
-J\frac{d}{dt}\int_V m_x\,dV
\simeq{}&2aJS\dot q-JS\dot a(x_1+x_2-2q)\nonumber\\
&-JS\dot b(x_2-x_1)-JS\int_{x_1}^{x_2}\partial_t r\,dx.
\label{eq:profileasymptotic}
\end{align}

Rotating the magnetization inside $V$ about $\hat{\bm x}$ by $\bm m^\varepsilon=R_V(\varepsilon)\bm m$, with $\partial E/\partial\bm m_i=-\mu_0M_s v\,\bm H_{{\rm eff},i}$ where $v$ is the cell volume and $E[\bm m]=\int_{\rm wire}[A_{\rm ex}|\nabla\bm m|^2+K_u(1-m_x^2)]\,dV+E_d[\bm m]$ is the total wire energy, gives
\begin{align}
\left.\frac{dE[R_V(\varepsilon)\bm m]}{d\varepsilon}\right|_{\varepsilon=0}
={}&\sum_{i\in V}\frac{\partial E}{\partial\bm m_i}\cdot(\hat{\bm x}\times\bm m_i)\nonumber\\
={}&-\mu_0M_s v\sum_{i\in V}\bm H_{{\rm eff},i}\cdot(\hat{\bm x}\times\bm m_i)\nonumber\\
={}&-\tau_c[\bm m].
\label{eq:virtualtorque}
\end{align}

Let $\Phi[\bm m]\in(-\pi,\pi]$ denote the azimuthal angle of the cross-section-averaged magnetization in the $(y,z)$ plane at the fitted center $q\in(x_1,x_2)$, measured from $+\hat{\bm y}$ toward $+\hat{\bm z}$. At a uniform physical reference temperature $T$ and numerical bath temperature $\Theta=(\Delta x/a_{\rm eff})T$, the constrained partition function and angular free energy $F(\varphi)=Sf(\varphi)=-k_{\rm B}\Theta\ln Z(\varphi)$ are given by
\begin{equation}
Z(\varphi)=\int_{\mathcal C}\mathcal D\bm m\,\delta_{2\pi}\bigl(\Phi[\bm m]-\varphi\bigr)e^{-E[\bm m]/(k_{\rm B}\Theta)},
\label{eq:partition}
\end{equation}
where $\mathcal D\bm m=\prod_{i=1}^N (4\pi)^{-1}\sin\theta_i\,d\theta_i\,d\psi_i$, $\delta_{2\pi}(z)=\sum_{n\in\mathbb Z}\delta(z-2\pi n)$, and $\mathcal C$ is the set of well-defined single-wall configurations ($A_{\rm dom}\ge 0.5$ and $N_0=1$ in Sec.~\ref{sec:model}). Since $R_V(\varepsilon)$ leaves every $m_{x,i}$ (hence $q$ and $\mathcal C$) and $\mathcal D\bm m$ invariant while shifting $\Phi[R_V(\varepsilon)\bm m]=\Phi[\bm m]+\varepsilon\pmod{2\pi}$, changing variables to $\bm m=R_V(\varphi-\varphi_0)\bm m'$ at fixed $\varphi_0$ removes $\varphi$ from the delta-function constraint, yielding $Z(\varphi)=\int_{\mathcal C}\mathcal D\bm m'\,\delta_{2\pi}(\Phi[\bm m']-\varphi_0)e^{-E[R_V(\varphi-\varphi_0)\bm m']/(k_{\rm B}\Theta)}$. Differentiating with respect to $\varphi$ via Eq.~\eqref{eq:virtualtorque} and returning to $\bm m$ gives $dZ/d\varphi=(k_{\rm B}\Theta)^{-1}Z(\varphi)\langle\tau_c\rangle_\varphi$, where $\langle\tau_c\rangle_\varphi$ is the constrained equilibrium mean torque at angle $\varphi$, and hence
\begin{equation}
\langle\tau_c\rangle_\varphi=k_{\rm B}\Theta\frac{d\ln Z(\varphi)}{d\varphi}=-S\frac{df}{d\varphi}.
\label{eq:meanconservativetorque}
\end{equation}

Along a gradient-driven trajectory $\bm m(t)$ with angle $\Phi(t)$, we write $\tau_c(t)=-Sf'[\Phi(t)]+\delta\tau_c(t)$, where $\delta\tau_c(t)$ retains both thermal fluctuations about the uniform-temperature conditional mean and driven internal-profile deviations. Equating Eqs.~\eqref{eq:balanceexact} and \eqref{eq:profileasymptotic} and dividing by $2aJS$ ($a>0$) gives
\begin{align}
\dot q\simeq{}&
-\frac{\gamma}{2a\mu_0M_s}f'(\Phi)
+\frac{\delta\tau_c+\tau_{\rm th}}{2aJS}\nonumber\\
&-\frac{\alpha}{2aS}\int_V(\hat{\bm x}\times\bm m)\cdot\dot{\bm m}\,dV\nonumber\\
&+\frac{1}{2a}\left[\dot a(x_1+x_2-2q)+\dot b(x_2-x_1)+\int_{x_1}^{x_2}\partial_t r\,dx\right].
\label{eq:velocityfull}
\end{align}
For the unit Walker reference profile $\bm m_W=(\tanh X,\,\sech X\cos\Phi,\,\sech X\sin\Phi)$, one has $(\hat{\bm x}\times\bm m_W)\cdot\dot{\bm m}_W=m_{W,y}\dot m_{W,z}-m_{W,z}\dot m_{W,y}=\sech^2 X\,\dot\Phi$, which integrates to $\int_V(\hat{\bm x}\times\bm m_W)\cdot\dot{\bm m}_W\,dV\simeq 2S\Delta\dot\Phi$ in the far-boundary limit. Adding and subtracting this reference in Eq.~\eqref{eq:velocityfull} yields
\begin{equation}
\dot q\simeq
-\frac{\gamma}{2\mu_0M_s}\frac{f'[\Phi(t)]}{a(t)}
-\alpha\frac{\Delta(t)}{a(t)}\dot\Phi(t)
+u(t),
\label{eq:velocityreference}
\end{equation}
with the remaining velocity
\begin{align}
u(t)\equiv{}&\frac{\delta\tau_c+\tau_{\rm th}}{2aJS}
-\frac{\alpha}{2aS}\left[\int_V(\hat{\bm x}\times\bm m)\cdot\dot{\bm m}\,dV-2S\Delta\dot\Phi\right]\nonumber\\
&+\frac{\dot a(x_1+x_2-2q)+\dot b(x_2-x_1)}{2a}
+\frac{1}{2a}\int_{x_1}^{x_2}\partial_t r\,dx.
\label{eq:remainingvelocity}
\end{align}
Integrating Eq.~\eqref{eq:velocityreference} over $[0,t]$ and taking the ensemble average $\langle\cdot\rangle$ over independent realizations, we define
\begin{equation}
\bar u(t)\equiv\frac{d}{dt}\left\langle\int_0^t u(s)\,ds\right\rangle.
\label{eq:remainingmean}
\end{equation}
Replacing $a(t)$ and $\Delta(t)$ in the two explicit reference terms by constant effective parameters $a$ and $\Delta$ and differentiating $\langle q(t)-q(0)\rangle$ with respect to $t$ gives
\begin{equation}
\frac{d\langle q(t)\rangle}{dt}\simeq
\bar u(t)
-\frac{\gamma}{2a\mu_0M_s}\left\langle f'[\Phi(t)]\right\rangle
-\frac{\alpha\Delta}{a}\frac{d\langle\Phi(t)\rangle}{dt}.
\label{eq:meanvelocitywithbackground}
\end{equation}

Without the demagnetizing interaction, $E[\bm m]=\int_{\rm wire}[A_{\rm ex}|\nabla\bm m|^2+K_u(1-m_x^2)]\,dV$ is invariant under a global spin rotation $\bm m(\bm r)\mapsto R(\varepsilon)\bm m(\bm r)$ about $\hat{\bm x}$ for any $\varepsilon$ ($R^{\mathsf T}R=\mathbf I$ preserves $|\nabla\bm m|^2$ while $m_x$ is unchanged). Changing variables $\bm m=R(\varepsilon)\bm m'$ in Eq.~\eqref{eq:partition} gives $Z(\varphi+\varepsilon)=Z(\varphi)$ for all $\varepsilon$, and thus
\begin{equation}
f'(\varphi)=0\qquad\text{(without the demagnetizing interaction)}.
\label{eq:meanangularnodemag}
\end{equation}

With the demagnetizing interaction included, the dipolar energy $E_d[\bm m]=\frac{1}{2}\mu_0M_s^2 v\sum_{i,j}\bm m_i^{\mathsf T}\mathsf N_{ij}\bm m_j$ [Eq.~\eqref{eq:newell_tensor}] couples spin orientations to cell separations and wire surfaces. Since $R^{\mathsf T}(\varepsilon)\mathsf N_{ij}R(\varepsilon)\neq\mathsf N_{ij}$ in general, spin-only rotational invariance is broken. For a square cross section ($|y|,|z|\le w/2$), two discrete symmetries remain. First, a simultaneous spatial and spin rotation by $\pi/2$ about $\hat{\bm x}$, $(y,z)\mapsto(-z,y)$ with $\bm m\mapsto R(\pi/2)\bm m$, preserves $E[\bm m]$, $\mathcal D\bm m$, and $\mathcal C$ while shifting $\Phi\mapsto\Phi+\pi/2$, giving $f(\varphi+\pi/2)=f(\varphi)$. Second, mirror reflection $z\mapsto -z$ [which maps the axial vector $\bm m$ to $(-m_x,-m_y,m_z)$] combined with global reversal $\bm m\mapsto -\bm m$ (since $E[-\bm m]=E[\bm m]$ at zero applied field) yields the energy-preserving transformation $\bm m'(x,y,z)=[m_x(x,y,-z),\,m_y(x,y,-z),\,-m_z(x,y,-z)]$, which preserves $u_x$ and $\mathcal C$ while mapping $\Phi\mapsto -\Phi$, giving $f(-\varphi)=f(\varphi)$.

Even parity eliminates sine harmonics and $\pi/2$ periodicity restricts cosine harmonics to multiples of four:
\begin{equation}
\begin{aligned}
f(\varphi)&=A_0+\sum_{k=1}^{\infty}A_{4k}\cos(4k\varphi),\\
-f'(\varphi)&=\sum_{k=1}^{\infty}4k\,A_{4k}\sin(4k\varphi).
\end{aligned}
\label{eq:allowedfourier}
\end{equation}
Substituting Eq.~\eqref{eq:allowedfourier} into Eq.~\eqref{eq:meanvelocitywithbackground} yields
\begin{align}
\frac{d\langle q\rangle}{dt}\simeq{}&\bar u(t)
+\frac{2\gamma A_4}{a\mu_0M_s}\langle\sin4\Phi\rangle
+\frac{4\gamma A_8}{a\mu_0M_s}\langle\sin8\Phi\rangle\nonumber\\
&+\frac{6\gamma A_{12}}{a\mu_0M_s}\langle\sin12\Phi\rangle
+\cdots-\frac{\alpha\Delta}{a}\frac{d\langle\Phi\rangle}{dt}.
\label{eq:angularvelocityexpanded}
\end{align}
The effective angular coefficients at $750~\mathrm{K}$ for $w=12$, $20$, $26$, $30$, and $40~\mathrm{nm}$ are
$A_4=(-0.21\pm0.22)$, $(0.75\pm0.12)$,
$(4.76\pm0.08)$, $(8.83\pm0.14)$, and
$(16.7\pm0.3)$, respectively, in units of
$10^{-5}~\mathrm{J/m^2}$.
The corresponding coefficients $A_8$ are
$(0.03\pm0.24)$, $(-0.05\pm0.09)$,
$(0.33\pm0.07)$, $(0.80\pm0.10)$, and
$(1.69\pm0.11)$ in the same units.
The velocity prefactors $2\gamma A_4/(a\mu_0M_s)$ are
$-0.7$, $2.5$, $15.6$, $28.8$, and
$54.0~\mathrm{nm/ns}$.

Also, starting from $\Phi(0)=\pi/2$, the mean angular changes over the first nanosecond in the $500$--$1000~\mathrm{K}$ gradient are $-0.42$, $-0.55$, $-0.66$, $-0.70$, and $-0.79~\mathrm{rad}$ for $w=12$, $20$, $26$, $30$, and $40~\mathrm{nm}$.
The time averages of $\langle\sin4\Phi\rangle$ over this interval are $-0.12\pm0.03$, $-0.48\pm0.02$, $-0.52\pm0.01$, $-0.57\pm0.01$, and $-0.54\pm0.01$, respectively.
The leading angular contribution is consistent with zero
at $w=12~\mathrm{nm}$ and becomes stronger in wider wires
as the velocity prefactor increases.

For $w=40~\mathrm{nm}$ in the $500$--$1000~\mathrm{K}$ gradient, the wall starts at $x=L_x/2=600~\mathrm{nm}$, where the initial temperature is $750~\mathrm{K}$. We estimate $A_4$ and $A_8$ from uniform-temperature simulations
and interpolate their values at $694$ and $833~\mathrm{K}$ to the
temperature at the wall center, $T[q(t)]$.
We set $A_{12}=0$ and evaluate the angular and damping terms along 150 transport trajectories.
For the remaining velocity, we use the mean obtained from trajectories over $0$--$5~\mathrm{ns}$, $+15.11~\mathrm{nm/ns}$.

To quantify the spread associated with the angular torque, we integrate the first term on the right-hand side of Eq.~\eqref{eq:velocityreference} along each trajectory over the first nanosecond in the $500$--$1000~\mathrm{K}$ gradient. We evaluate the angular coefficients at the wall-center temperature as described above. For 150 trajectories at each width, the standard deviation of this angular displacement is approximately $0.6~\mathrm{nm}$ at $w=20~\mathrm{nm}$ and $6.2~\mathrm{nm}$ at $w=40~\mathrm{nm}$. Hence, at larger widths, there is a larger spread in the displacement associated with the angular torque.

\nocite{*}
\bibliography{ref}

@article{Evans2014,
  title = {Atomistic spin model simulations of magnetic nanomaterials},
  author = {Evans, R. F. L. and Fan, W. J. and Chureemart, P. and Ostler, T. A. and Ellis, M. O. A. and Chantrell, R. W.},
  journal = {J. Phys.: Condens. Matter},
  volume = {26},
  number = {10},
  pages = {103202},
  year = {2014},
  doi = {10.1088/0953-8984/26/10/103202}
}

@article{Akanda2023,
doi = {10.1088/1361-648X/accfdc},
url = {https://doi.org/10.1088/1361-648X/accfdc},
year = {2023},
month = {may},
publisher = {IOP Publishing},
volume = {35},
number = {31},
pages = {315701},
author = {Akanda, M A S and Islam, M T and Wang, X R},
title = {Role of {SSW} on thermal-gradient induced domain-wall dynamics},
journal = {J. Phys.: Condens. Matter}
}

@article{Gavriloaea2025,
  title = {Domain wall dynamics driven by a transient laser-induced magnetization},
  author = {Gavriloaea, Paul-Iulian and Saugar, El{\'{\i}}as and Otxoa, Rub{\'e}n and Chubykalo-Fesenko, Oksana},
  journal = {Phys. Rev. B},
  volume = {111},
  issue = {5},
  pages = {054411},
  numpages = {14},
  year = {2025},
  month = {Feb},
  publisher = {American Physical Society},
  doi = {10.1103/PhysRevB.111.054411},
  url = {https://link.aps.org/doi/10.1103/PhysRevB.111.054411}
}

@article{Chen2019,
  title = {{Landau}-{Lifshitz}-{Bloch} equation for domain wall motion in antiferromagnets},
  author = {Chen, Z. Y. and Yan, Z. R. and Qin, M. H. and Liu, J.-M.},
  journal = {Phys. Rev. B},
  volume = {99},
  issue = {21},
  pages = {214436},
  numpages = {7},
  year = {2019},
  month = {Jun},
  publisher = {American Physical Society},
  doi = {10.1103/PhysRevB.99.214436},
  url = {https://link.aps.org/doi/10.1103/PhysRevB.99.214436}
}

@article{Aharoni1998,
    author = {Aharoni, Amikam},
    title = {Demagnetizing factors for rectangular ferromagnetic prisms},
    journal = {J. Appl. Phys.},
    volume = {83},
    number = {6},
    pages = {3432--3434},
    year = {1998},
    month = {03},
    doi = {10.1063/1.367113},
    url = {https://doi.org/10.1063/1.367113}
}

@article{Atxitia2017,
  doi = {10.1088/1361-6463/50/3/033003},
  url = {https://doi.org/10.1088/1361-6463/50/3/033003},
  year = {2016},
  month = {dec},
  publisher = {IOP Publishing},
  volume = {50},
  number = {3},
  pages = {033003},
  author = {Atxitia, U and Hinzke, D and Nowak, U},
  title = {Fundamentals and applications of the {Landau}--{Lifshitz}--{Bloch} equation},
  journal = {J. Phys. D: Appl. Phys.}
}

@article{Braun1993,
  title = {Thermally Activated Magnetization Reversal in Elongated Ferromagnetic Particles},
  author = {Braun, Hans-Benjamin},
  journal = {Phys. Rev. Lett.},
  volume = {71},
  issue = {21},
  pages = {3557--3560},
  numpages = {0},
  year = {1993},
  month = {Nov},
  publisher = {American Physical Society},
  doi = {10.1103/PhysRevLett.71.3557},
  url = {https://link.aps.org/doi/10.1103/PhysRevLett.71.3557}
}

@article{Brown1963,
  title = {Thermal Fluctuations of a Single-Domain Particle},
  author = {Brown, William Fuller},
  journal = {Phys. Rev.},
  volume = {130},
  issue = {5},
  pages = {1677--1686},
  numpages = {0},
  year = {1963},
  month = {Jun},
  publisher = {American Physical Society},
  doi = {10.1103/PhysRev.130.1677},
  url = {https://link.aps.org/doi/10.1103/PhysRev.130.1677}
}

@article{Chico2014,
  title = {Thermally driven domain-wall motion in {Fe} on {W(110)}},
  author = {Chico, Jonathan and Etz, Corina and Bergqvist, Lars and Eriksson, Olle and Fransson, Jonas and Delin, Anna and Bergman, Anders},
  journal = {Phys. Rev. B},
  volume = {90},
  issue = {1},
  pages = {014434},
  numpages = {10},
  year = {2014},
  month = {Jul},
  publisher = {American Physical Society},
  doi = {10.1103/PhysRevB.90.014434},
  url = {https://link.aps.org/doi/10.1103/PhysRevB.90.014434}
}

@article{Chubykalo2006,
  title = {Dynamic approach for micromagnetics close to the {Curie} temperature},
  author = {Chubykalo-Fesenko, O. and Nowak, U. and Chantrell, R. W. and Garanin, D.},
  journal = {Phys. Rev. B},
  volume = {74},
  issue = {9},
  pages = {094436},
  numpages = {5},
  year = {2006},
  month = {Sep},
  publisher = {American Physical Society},
  doi = {10.1103/PhysRevB.74.094436},
  url = {https://link.aps.org/doi/10.1103/PhysRevB.74.094436}
}

@article{Courtes2024,
  title = {Micromagnetic simulations of the size dependence of the {Curie} temperature in ferromagnetic nanowires and nanolayers},
  journal = {J. Magn. Magn. Mater.},
  volume = {598},
  pages = {172040},
  year = {2024},
  issn = {0304-8853},
  doi = {10.1016/j.jmmm.2024.172040},
  url = {https://www.sciencedirect.com/science/article/pii/S0304885324003317},
  author = {Cl{\'e}mentine Court{\`e}s and Matthieu Boileau and Rapha{\"e}l C{\^o}te and Paul-Antoine Hervieux and Giovanni Manfredi}
}

@article{Duine2007,
  title = {Thermally Assisted Current-Driven Domain-Wall Motion},
  author = {Duine, R. A. and N{\'u}{\~n}ez, A. S. and MacDonald, A. H.},
  journal = {Phys. Rev. Lett.},
  volume = {98},
  issue = {5},
  pages = {056605},
  numpages = {4},
  year = {2007},
  month = {Feb},
  publisher = {American Physical Society},
  doi = {10.1103/PhysRevLett.98.056605},
  url = {https://link.aps.org/doi/10.1103/PhysRevLett.98.056605}
}

@article{Garanin1997,
  title = {{Fokker}-{Planck} and {Landau}-{Lifshitz}-{Bloch} equations for classical ferromagnets},
  author = {Garanin, D. A.},
  journal = {Phys. Rev. B},
  volume = {55},
  issue = {5},
  pages = {3050--3057},
  numpages = {0},
  year = {1997},
  month = {Feb},
  publisher = {American Physical Society},
  doi = {10.1103/PhysRevB.55.3050},
  url = {https://link.aps.org/doi/10.1103/PhysRevB.55.3050}
}

@article{GarciaPalacios1998,
  title = {Langevin-dynamics study of the dynamical properties of small magnetic particles},
  author = {Garc{\'{\i}}a-Palacios, Jos{\'e} Luis and L{\'a}zaro, Francisco J.},
  journal = {Phys. Rev. B},
  volume = {58},
  issue = {22},
  pages = {14937--14958},
  numpages = {0},
  year = {1998},
  month = {Dec},
  publisher = {American Physical Society},
  doi = {10.1103/PhysRevB.58.14937},
  url = {https://link.aps.org/doi/10.1103/PhysRevB.58.14937}
}

@article{Gilbert2004,
  author = {Gilbert, T. L.},
  journal = {IEEE Trans. Magn.},
  title = {A phenomenological theory of damping in ferromagnetic materials},
  year = {2004},
  volume = {40},
  number = {6},
  pages = {3443--3449},
  doi = {10.1109/TMAG.2004.836740}
}

@article{Grinstein2003,
  title = {Coarse Graining in Micromagnetics},
  author = {Grinstein, G. and Koch, R. H.},
  journal = {Phys. Rev. Lett.},
  volume = {90},
  issue = {20},
  pages = {207201},
  numpages = {4},
  year = {2003},
  month = {May},
  publisher = {American Physical Society},
  doi = {10.1103/PhysRevLett.90.207201},
  url = {https://link.aps.org/doi/10.1103/PhysRevLett.90.207201}
}

@article{Hahn2019,
  doi = {10.1088/2399-6528/ab31e6},
  url = {https://doi.org/10.1088/2399-6528/ab31e6},
  year = {2019},
  month = {jul},
  publisher = {IOP Publishing},
  volume = {3},
  number = {7},
  pages = {075009},
  author = {Hahn, Marc Benjamin},
  title = {Temperature in micromagnetism: cell size and scaling effects of the stochastic {Landau}--{Lifshitz} equation},
  journal = {J. Phys. Commun.}
}

@article{Hinzke1998,
  title = {Magnetization switching in a {Heisenberg} model for small ferromagnetic particles},
  author = {Hinzke, D. and Nowak, U.},
  journal = {Phys. Rev. B},
  volume = {58},
  issue = {1},
  pages = {265--272},
  numpages = {0},
  year = {1998},
  month = {Jul},
  publisher = {American Physical Society},
  doi = {10.1103/PhysRevB.58.265},
  url = {https://link.aps.org/doi/10.1103/PhysRevB.58.265}
}

@article{Hinzke2011,
  title = {Domain Wall Motion by the Magnonic Spin {Seebeck} Effect},
  author = {Hinzke, D. and Nowak, U.},
  journal = {Phys. Rev. Lett.},
  volume = {107},
  issue = {2},
  pages = {027205},
  numpages = {4},
  year = {2011},
  month = {Jul},
  publisher = {American Physical Society},
  doi = {10.1103/PhysRevLett.107.027205},
  url = {https://link.aps.org/doi/10.1103/PhysRevLett.107.027205}
}

@article{Jiang2013,
  title = {Direct Imaging of Thermally Driven Domain Wall Motion in Magnetic Insulators},
  author = {Jiang, Wanjun and Upadhyaya, Pramey and Fan, Yabin and Zhao, Jing and Wang, Minsheng and Chang, Li-Te and Lang, Murong and Wong, Kin L. and Lewis, Mark and Lin, Yen-Ting and Tang, Jianshi and Cherepov, Sergiy and Zhou, Xuezhi and Tserkovnyak, Yaroslav and Schwartz, Robert N. and Wang, Kang L.},
  journal = {Phys. Rev. Lett.},
  volume = {110},
  issue = {17},
  pages = {177202},
  numpages = {5},
  year = {2013},
  month = {Apr},
  publisher = {American Physical Society},
  doi = {10.1103/PhysRevLett.110.177202},
  url = {https://link.aps.org/doi/10.1103/PhysRevLett.110.177202}
}

@article{Kazantseva2008,
  title = {Towards multiscale modeling of magnetic materials: Simulations of {FePt}},
  author = {Kazantseva, N. and Hinzke, D. and Nowak, U. and Chantrell, R. W. and Atxitia, U. and Chubykalo-Fesenko, O.},
  journal = {Phys. Rev. B},
  volume = {77},
  issue = {18},
  pages = {184428},
  numpages = {7},
  year = {2008},
  month = {May},
  publisher = {American Physical Society},
  doi = {10.1103/PhysRevB.77.184428},
  url = {https://link.aps.org/doi/10.1103/PhysRevB.77.184428}
}

@incollection{Landau1935,
  title = {On the theory of the dispersion of magnetic permeability in ferromagnetic bodies},
  note = {Reprinted from Phys. Z. Sowjetunion \textbf{8}, 153 (1935)},
  editor = {Pitaevski, L. P.},
  booktitle = {Perspectives in Theoretical Physics},
  publisher = {Pergamon},
  address = {Amsterdam},
  pages = {51--65},
  year = {1992},
  isbn = {978-0-08-036364-6},
  doi = {10.1016/B978-0-08-036364-6.50008-9},
  url = {https://www.sciencedirect.com/science/article/pii/B9780080363646500089},
  author = {Landau, L. and Lifshitz, E.}
}

@article{Leliaert2017,
  author = {Leliaert, J. and Mulkers, J. and De Clercq, J. and Coene, A. and Dvornik, M. and Van Waeyenberge, B.},
  title = {Adaptively time stepping the stochastic {Landau}-{Lifshitz}-{Gilbert} equation at nonzero temperature: Implementation and validation in {MuMax3}},
  journal = {AIP Adv.},
  volume = {7},
  number = {12},
  pages = {125010},
  year = {2017},
  month = {12},
  issn = {2158-3226},
  doi = {10.1063/1.5003957},
  url = {https://doi.org/10.1063/1.5003957}
}

@article{Martinez2007,
  title = {Thermal effects in domain wall motion: Micromagnetic simulations and analytical model},
  author = {Martinez, E. and Lopez-Diaz, L. and Torres, L. and Tristan, C. and Alejos, O.},
  journal = {Phys. Rev. B},
  volume = {75},
  issue = {17},
  pages = {174409},
  numpages = {11},
  year = {2007},
  month = {May},
  publisher = {American Physical Society},
  doi = {10.1103/PhysRevB.75.174409},
  url = {https://link.aps.org/doi/10.1103/PhysRevB.75.174409}
}

@article{Moretti2017,
  title = {Domain wall motion by localized temperature gradients},
  author = {Moretti, Simone and Raposo, Victor and Martinez, Eduardo and Lopez-Diaz, Luis},
  journal = {Phys. Rev. B},
  volume = {95},
  issue = {6},
  pages = {064419},
  numpages = {10},
  year = {2017},
  month = {Feb},
  publisher = {American Physical Society},
  doi = {10.1103/PhysRevB.95.064419},
  url = {https://link.aps.org/doi/10.1103/PhysRevB.95.064419}
}

@article{Newell1993,
  title = {A generalization of the demagnetizing tensor for nonuniform magnetization},
  author = {Newell, Andrew J. and Williams, Wyn and Dunlop, David J.},
  journal = {J. Geophys. Res.},
  volume = {98},
  number = {B6},
  pages = {9551--9555},
  year = {1993},
  month = {Jun},
  publisher = {American Geophysical Union (AGU)},
  doi = {10.1029/93JB00694}
}

@article{Schlickeiser2014,
  title = {Role of Entropy in Domain Wall Motion in Thermal Gradients},
  author = {Schlickeiser, F. and Ritzmann, U. and Hinzke, D. and Nowak, U.},
  journal = {Phys. Rev. Lett.},
  volume = {113},
  issue = {9},
  pages = {097201},
  numpages = {5},
  year = {2014},
  month = {Aug},
  publisher = {American Physical Society},
  doi = {10.1103/PhysRevLett.113.097201},
  url = {https://link.aps.org/doi/10.1103/PhysRevLett.113.097201}
}

@article{Schryer1974,
  title = {The motion of $180^\circ$ domain walls in uniform dc magnetic fields},
  author = {Schryer, N. L. and Walker, L. R.},
  journal = {J. Appl. Phys.},
  volume = {45},
  number = {12},
  pages = {5406--5421},
  year = {1974},
  month = {Dec},
  publisher = {AIP Publishing},
  doi = {10.1063/1.1663252}
}

@article{Tejo2026,
  title = {Thermally driven stochastic magnetic-state selection and competing skyrmion annihilation pathways},
  author = {Tejo, F. and Cort{\'e}s-Ortu{\~n}o, D. and Escrig, J.},
  journal = {J. Magn. Magn. Mater.},
  volume = {658},
  pages = {174646},
  year = {2026},
  month = {Nov},
  publisher = {Elsevier BV},
  doi = {10.1016/j.jmmm.2026.174646}
}

@article{Torrejon2012,
  title = {Unidirectional Thermal Effects in Current-Induced Domain Wall Motion},
  author = {Torrejon, J. and Malinowski, G. and Pelloux, M. and Weil, R. and Thiaville, A. and Curiale, J. and Lacour, D. and Montaigne, F. and Hehn, M.},
  journal = {Phys. Rev. Lett.},
  volume = {109},
  issue = {10},
  pages = {106601},
  numpages = {5},
  year = {2012},
  month = {Sep},
  publisher = {American Physical Society},
  doi = {10.1103/PhysRevLett.109.106601},
  url = {https://link.aps.org/doi/10.1103/PhysRevLett.109.106601}
}

@article{Uchida2008,
  title = {Observation of the spin {Seebeck} effect},
  author = {Uchida, K. and Takahashi, S. and Harii, K. and Ieda, J. and Koshibae, W. and Ando, K. and Maekawa, S. and Saitoh, E.},
  journal = {Nature},
  volume = {455},
  pages = {778--781},
  year = {2008},
  month = {Oct},
  publisher = {Springer Science and Business Media LLC},
  doi = {10.1038/nature07321}
}

@article{Vansteenkiste2014,
  title = {The design and verification of {MuMax3}},
  author = {Vansteenkiste, Arne and Leliaert, Jonathan and Dvornik, Mykola and Helsen, Mathias and Garcia-Sanchez, Felipe and Van Waeyenberge, Bartel},
  journal = {AIP Adv.},
  volume = {4},
  number = {10},
  pages = {107133},
  year = {2014},
  month = {Oct},
  publisher = {AIP Publishing},
  doi = {10.1063/1.4899186}
}

@article{Yamanouchi2007,
  title = {Universality Classes for Domain Wall Motion in the Ferromagnetic Semiconductor {(Ga,Mn)As}},
  author = {Yamanouchi, M. and Ieda, J. and Matsukura, F. and Barnes, S. E. and Maekawa, S. and Ohno, H.},
  journal = {Science},
  volume = {317},
  number = {5845},
  pages = {1726--1729},
  year = {2007},
  month = {Sep},
  publisher = {American Association for the Advancement of Science (AAAS)},
  doi = {10.1126/science.1145516}
}

@article{Yan2011,
  title = {All-Magnonic Spin-Transfer Torque and Domain Wall Propagation},
  author = {Yan, P. and Wang, X. S. and Wang, X. R.},
  journal = {Phys. Rev. Lett.},
  volume = {107},
  issue = {17},
  pages = {177207},
  numpages = {5},
  year = {2011},
  month = {Oct},
  publisher = {American Physical Society},
  doi = {10.1103/PhysRevLett.107.177207},
  url = {https://link.aps.org/doi/10.1103/PhysRevLett.107.177207}
}

@article{Yan2015Recoil,
  title = {Thermodynamic magnon recoil for domain wall motion},
  author = {Yan, Peng and Cao, Yunshan and Sinova, Jairo},
  journal = {Phys. Rev. B},
  volume = {92},
  issue = {10},
  pages = {100408(R)},
  numpages = {5},
  year = {2015},
  month = {Sep},
  publisher = {American Physical Society},
  doi = {10.1103/PhysRevB.92.100408},
  url = {https://link.aps.org/doi/10.1103/PhysRevB.92.100408}
}

@article{Yang2008,
  title = {Magnetic domain-wall velocity oscillations in permalloy nanowires},
  author = {Yang, Jusang and Nistor, Corneliu and Beach, G. S. D. and Erskine, J. L.},
  journal = {Phys. Rev. B},
  volume = {77},
  issue = {1},
  pages = {014413},
  numpages = {6},
  year = {2008},
  month = {Jan},
  publisher = {American Physical Society},
  doi = {10.1103/PhysRevB.77.014413},
  url = {https://link.aps.org/doi/10.1103/PhysRevB.77.014413}
}

@article{Miltat2018,
  title = {Brownian motion of magnetic domain walls and skyrmions, and their diffusion constants},
  author = {Miltat, Jacques and Rohart, Stanislas and Thiaville, Andr{\'e}},
  journal = {Phys. Rev. B},
  volume = {97},
  issue = {21},
  pages = {214426},
  numpages = {9},
  year = {2018},
  month = {Jun},
  publisher = {American Physical Society},
  doi = {10.1103/PhysRevB.97.214426},
  url = {https://link.aps.org/doi/10.1103/PhysRevB.97.214426}
}

\end{document}